\documentclass[amsmath]{aastex702}

\usepackage{dsfont}
\usepackage[OT1]{fontenc}

\begin{document}

\title{
Stellar and Planetary Oscillations including Rotation and Tides (\texttt{SPORT}): GPU-accelerated, non-perturbative calculations of normal modes and driven waves in rapid rotators
}

\author[orcid=0000-0001-9420-5194,sname='JD']{Janosz W. Dewberry}
\affiliation{
    Department of Astronomy,
    University of Massachusetts Amherst,
    710 N Pleasant St, Amherst, MA 01003, USA
}
\email[show]{jdewberry@umass.edu}

\author[0000-0002-4940-9929]{Christopher R. Mankovich}
\affiliation{
    Jet Propulsion Laboratory, California Institute of Technology, 4800 Oak Grove Dr., Pasadena, CA 91109, USA
}
\email{mankovich@jpl.nasa.gov}

\author[0009-0001-3587-0378]{Guangyi Zhang}
\affiliation{
Division of Physics, Mathematics and Astronomy, California Institute of Technology, Pasadena, CA 91125, USA
}
\email{gzhang3@caltech.edu}

\author[orcid=0000-0001-8283-3425,sname='YS']{Yubo Su}
\affiliation{Canadian Institute for Theoretical Astrophysics, 60 St. George
Street, Toronto, ON M5S 3H8, Canada}
\email{yubo56@gmail.com}

\author[0000-0003-2872-5153]{Samantha C. Wu}
\affiliation{Center for Interdisciplinary Exploration \& Research in Astrophysics (CIERA), Physics \& Astronomy, Northwestern University, Evanston, IL 60202, USA
}
\email{}

\author[orcid=0000-0002-4739-046X]{Mithi Alexa C. de los Reyes}
\affiliation{
    Department of Physics and Astronomy, Amherst College, 6 East Drive, Amherst, MA 01002, USA
}
\email{}
\begin{abstract}
Rapid rotation complicates the process of computing asteroseismic oscillations and tidally driven waves in stars and gaseous planets. Centrifugal flattening and the Coriolis force add significantly to the numerical expense of such calculations, by making the eigenvalue and boundary value problems governing linear oscillations irreducibly two-dimensional. We present a domain-decomposed collocation method for computing both the oscillation modes and dynamical tides of centrifugally flattened fluid bodies that is fully non-perturbative with respect to the effects of barotropic rotation. Our approach includes a new spheroidal coordinate mapping, a parallelizable method for building global solutions from discrete boundary Green's functions computed independently in local subdomains, and an improved treatment of viscous dissipation in distorted bodies. We provide an open-source implementation of our method that uses \texttt{JAX} to enable GPU-acceleration and automatic differentiation.
\end{abstract}



\section{Introduction}
The global, free oscillation modes of the Sun and other stars provide one of our clearest windows onto their internal structure and properties \citep{Aerts2021}. In recent years, the oscillations of Saturn---detected through their influence on the planet's rings \citep{Marley1993}---have shed surprising light on the interiors of gas giant planets \citep{Hedman2013,Fuller2014,Mankovich2021}. Related to but distinct from free oscillations, tidally driven waves have been detected directly in a growing number of binary systems \citep{Fuller2017}. Meanwhile, measurements of the solar system giant planets' dynamic gravitational potentials by past \citep{Iess2019}, present \citep{Durante2020}, and future \citep{Parisi2024} orbiter spacecraft provide additional information about their tidal distortion, as quantified by their tidal Love numbers. Moreover, the orbital architectures of populations of both stellar binaries \citep{Verbunt1995} and exoplanet systems \citep{Winn2010} offer indirect evidence of past energy dissipation by tidal interactions.

A large number of the oscillating stars detected by Kepler, TESS, and soon Plato are rapidly rotating \citep{Aerts2024}. Similarly, tidal synchronization leads to rapid rotation in many close binary and exoplanet systems \citep{Lurie2017}. Here in our solar system, Jupiter and Saturn rotate at roughly $30\%$ and $40\%$ of their dynamical frequencies, respectively \citep{Yu2009,Mankovich2019,Militzer2019}. Such rapid rotation complicates numerical calculations of both free oscillations and driven waves, because the Coriolis force and centrifugal distortion impede separation of the partial differential equations governing wave motions, even under linear approximations \citep[e.g.,][]{Unno1989}. Beyond merely quantitative changes to oscillation mode frequencies, rapid and/or differential rotation makes qualitative changes to inertial \citep{Wu2005}, gravito-inertial \citep{Ballot2012,Takata2013,Prat2018}, and acoustic \citep{Reese2009a,Reese2009b,Reese2013,Lignieres2010} wave propagation that are not well captured by perturbative modifications of the one-dimensional oscillation equations.

This paper refines non-perturbative methods for computing both the free oscillation modes and dynamical tides of rapidly rotating, centrifugally flattened stars and fluid planets. We provide incremental improvements to methods developed previously for the calculation of centrifugal flattening itself from a spherically symmetric equilibrium \citep{Houdayer2023}, and for the projection of the oscillation equations onto spherical harmonics \citep{Reese2006,Reese2009b,Reese2013,Reese2021,Ouazzani2012,Xu2017}. More substantially, we introduce a new coordinate mapping between spherical and arbitrary spheroidal coordinates \citep[see, e.g.,][]{Rieutord2016} that features universally continuous first and second derivatives. Additionally, we develop a direct, domain-decomposed collocation method that involves building global solutions out of local solutions to entirely independent boundary value problems posed in each subdomain of the flattened body. The independence of the local solutions makes the most expensive part of the calculation embarrassingly parallelizable. To compute normal modes, we couple this direct method with Arnoldi iteration informed by eigenvalues estimated from rational approximation of randomly scalarized resolvents \citep{Bruno2026}. Finally, we update previously developed \citep{Dewberry2023} viscous calculations of the oscillation modes of flattened planets and stars.

All of these advances have been collected in a software package called Stellar and Planetary Oscillations including Rotation and Tides (\texttt{SPORT}). \texttt{SPORT} has been built on \texttt{JAX} \citep{JAX}, which enables both GPU-acceleration and automatic differentiation. This package has been released as open-source software,\footnote{
Freely available at \href{https://github.com/dewberryjanosz/sport}{https://github.com/dewberryjanosz/sport}
} along with example scripts that perform the underlying calculations and generate all of the figures in this manuscript.

This paper is laid out as follows. Section \ref{sec:methods} describes the basic equations solved (Section \ref{sec:eq}), our approach for flattening equilbrium models (Section \ref{sec:flat}-\ref{sec:aaa}), a new coordinate mapping (Section \ref{sec:coords}), the method used for driven tidal wave calculations (Sections \ref{sec:lwave}-\ref{sec:tides}), our treatments of frictional and viscous wave attenuation (Section \ref{sec:diss}), and the adaptation of tidal wave to normal mode oscillation calculations (Section \ref{sec:mode}). Section \ref{sec:ex} then presents example calculations of both tidal waves and normal mode oscillations for models of rotating planets and stars that are isentropic (Section \ref{sec:isen}), stably stratified (Section \ref{sec:strat}), partially stratified (Section \ref{sec:hetero}), and discontinuous (Section \ref{sec:discty}). Finally, Section \ref{sec:perf} presents performance benchmarks, Section \ref{sec:conc} summarizes and concludes, and Appendices \ref{app:proj}-\ref{app:visc} provide further details.

\section{Methods}\label{sec:methods}

\subsection{Basic equations}\label{sec:eq}
We start from a description of the dynamics of stars and gaseous planets by the self-gravitating fluid dynamic equations,
\begin{align}
\label{eq:cty0}
    \partial_t\rho + \nabla \cdot(\rho {\bf u})
    &=0,
\\\label{eq:EoM0}
    \rho(\partial_t + {\bf u}\cdot \nabla){\bf u}
    &=-\nabla P
    -\rho\nabla\Phi
    +{\bf F},
\\\label{eq:te0}
    \rho T(\partial_t + {\bf u}\cdot \nabla)S
    &=\nabla\cdot(\kappa\nabla T)
    + \mathcal{H},
\\\label{eq:poi0}
    \nabla^2\Phi 
    &=4\pi G\rho.
\end{align}
Here ${\bf u},\rho,P,\Phi,S,T,\kappa,\mathcal{H}$ are the fluid velocity, density, pressure, gravitational potential, specific entropy, temperature, thermal conductivity, and heating rate. Meanwhile $\partial_t$ denotes partial differentiation with respect to time (throughout, $\partial_i$ denotes partial differentiation with respect to coordinate $i$). Finally ${\bf F}$ comprises any additional forces (e.g., viscous, magnetic, tidal), and $G$ is the gravitational constant. These relations must be supplemented by an equation of state, and (for a magnetohydrodynamic system) the induction equation.

\texttt{SPORT} computes small-amplitude time-harmonic perturbations to a time-steady background state $\rho_0({\bf r}),P_0({\bf r}),s_0({\bf r}),\Phi_0({\bf r})$ with a purely rotating, axially symmetric velocity field
\begin{equation}
    {\bf u}_0({\bf r})
    ={\bf \Omega}\times {\bf r}
    =R\Omega\hat{\boldsymbol{\phi}},
\end{equation}
where ${\bf \Omega}=\Omega\hat{\bf z}$ is an angular velocity vector, $(r,\phi,\theta)$ are spherical polar coordinates, $(R=r\sin\theta, z=r\cos\theta,\phi)$ are cylindrical polar coordinates, and hats denote unit basis vectors. The initial release of \texttt{SPORT} specializes to so-called ``barotropic'' states in which pressure and density share a one-to-one relationship: $P_0=P_0(\rho_0)$. Taking the curl of Equation \eqref{eq:EoM0} demonstrates that such a state can be identified with rotation profiles that depend only on cylindrical radius, so that $\Omega=\Omega(R)$. This includes rigidly rotating states with constant $\Omega$, which provide the primary focus for the examples described in this paper. Such states trivially satisfy  $\nabla\cdot(\rho_0{\bf u}_0)=0$, and are governed on short timescales by the mechanical force balance
\begin{equation}\label{eq:hstat}
    {\bf u}_0\cdot\nabla{\bf u}_0
    =-R\Omega^2\hat{\bf R}
    =-\frac{1}{\rho_0}\nabla P_0
    -\nabla\Phi_0.
\end{equation}
If $\Omega(R)$ is specified, this equation can be integrated directly, and incorporated into Poisson's equation for $\rho_0$ and $\Phi_0$ (see Section \ref{sec:flat}). The equation of state and adopted thermal structure then determine stability and longer term evolution. 

If thermal conductivity and non-adiabatic heating are ignored, introducing a Lagrangian displacement vector $\boldsymbol{\xi}=\boldsymbol{\xi}({\bf r},t)$ and taking the Lagrangian variation of Equations \eqref{eq:EoM0}-\eqref{eq:poi0} produces \citep[e.g.,][]{LyndenBell1967}
\begin{align}\label{eq:leomdt}
    (\partial_t + \Omega\partial_\phi)^2\boldsymbol{\xi}
    +2\boldsymbol{\Omega}\times(\partial_t + \Omega\partial_\phi)\boldsymbol{\xi}
    &=-R\boldsymbol{\xi}\cdot\nabla(\Omega^2)\hat{\bf R}
    +\nabla(
        \boldsymbol{\mathcal{G}}\cdot\boldsymbol{\xi}
        +c_A^2\nabla\cdot\boldsymbol{\xi}
    )
    -\boldsymbol{\mathcal{A}}\nabla\cdot\boldsymbol{\xi}
    -\nabla\delta\Phi
    +{\bf f},
\\\label{eq:lpoi}
    \nabla^2\delta\Phi
    &=4\pi G\nabla\cdot(\rho_0\boldsymbol{\xi}).
\end{align}
Here $\delta\Phi$ is an Eulerian perturbation to the gravitational potential of the object, ${\bf f}$ comprises additional forces per unit mass, $c_A^2=\Gamma_1P_0/\rho_0$ is the adiabatic sound speed, $\boldsymbol{\mathcal{G}}=\rho_0^{-1}\nabla\ P_0$ is the effective gravity, $\boldsymbol{\mathcal{A}}=\boldsymbol{\mathcal{G}} - c_A^2\nabla\ln\rho_0=\boldsymbol{\mathcal{G}}(1-\Gamma_1/\gamma_0)$ is a vector Schwarszchild discriminant, $\Gamma_1=\partial\ln P/\partial\ln \rho|_s$ is the first adiabatic exponent,  and $\gamma_0={\rm d}\ln P_0/{\rm d}\ln \rho_0$ is the effective adiabatic index of the barotropic background state. Both $\Gamma_1$ and $\gamma_0$ may be spatially variable, and their local disagreement produces convective instability ($\Gamma_1<\gamma_0$) or stable stratification ($\Gamma_1>\gamma_0$). These equations exclude terms that balance only in the case of barotropic background states \citep[see, e.g.,][]{Reese2013}. 

\texttt{SPORT} computes time-harmonic solutions with $\boldsymbol{\xi},\delta\Phi\propto\exp[{\rm i}(m\phi - \sigma t)]$ for an azimuthal wavenumber $m$ and frequency $\sigma$ (in the non-rotating frame). The equation of motion for such solutions reduces to
\begin{align}\label{eq:EoMcxi}
    \omega^2
    \boldsymbol{\xi}
    +2\text{i}\omega\boldsymbol{\Omega}\times\boldsymbol{\xi}
    -R\boldsymbol{\xi}\cdot\nabla(\Omega^2)\hat{\bf R}
    +\nabla(
        \boldsymbol{\mathcal{G}}\cdot\boldsymbol{\xi}
        +c_A^2\nabla\cdot\boldsymbol{\xi}
    )
    -\boldsymbol{\mathcal{A}}\nabla\cdot\boldsymbol{\xi}
    -\nabla\delta\Phi
    &=-{\bf f},
\end{align}
where $\omega=(\sigma-m\Omega)$ is a doppler-shifted frequency that is spatially variable in the presence of differential rotation. For ${\bf f}=0$, these equations pose an eigenvalue problem for the normal mode oscillations of the rotating body. In the presence of a finite-amplitude ${\bf f}$ and prescribed frequency $\sigma$ (e.g., those deriving from a tidal potential), they instead pose a boundary value problem for the spatial structure of the wavelike response to driving. \texttt{SPORT}'s primary functionality boils down to simultaneously solving Equations \eqref{eq:lpoi}-\eqref{eq:EoMcxi} for interior models of planets and stars that have been flattened to satisfy Equation \eqref{eq:hstat}. The following subsections provide details about the approach taken for these calculations.

\subsection{Flattening calculations}\label{sec:flat}
The centrifugal term in Equation \ref{eq:hstat} preferentially supports against gravitational attraction at the equator, generically ``flattening'' stellar and planetary equilibria. Numerous methods have been developed for computing flattened interior models \citep[e.g.,][]{Zharkov1978,Hachisu1986,Jackson2005,Hubbard2013,Rieutord2016,Nettelmann2021,Houdayer2023}. In addition to supporting the input of externally computed, arbitrarily flattened interior models, \texttt{SPORT} also calculates centrifugally flattened structure directly from 1D, nonrotating models, under the approximation that the flattened body retains the same dimensionless barotropic relationship between density and pressure.

In particular, note that Equation \eqref{eq:hstat} can be written as
\begin{equation}\label{eq:hs2}
    \frac{1}{\rho_0}\nabla P_0=-\nabla(\Phi_0  + \Phi_{\rm rot}),
\end{equation}
where
\begin{equation}
    \Phi_{\rm rot}=-\int_0^R x\Omega(x)^2{\rm d}x
\end{equation}
is a centrifugal potential determined by the differential rotation profile. Defining a pseudo-enthalpy $H_0=\int{\rm d}P_0/\rho_0$ so that it vanishes exactly at the surface of a putative rotating body, Equation \eqref{eq:hs2} can then be integrated from the center to give the dimensionless equation
\begin{equation}
    \frac{H_0}{H_c}
    = 1 
    - \frac{1}{H_c}\left(
        \Phi_0 
        - \Phi_c 
        + \frac{GM}{R_{\rm eq}}I
    \right),
\end{equation}
where subscript $c$'s denote central values, $M$ and $R_{\rm eq}$ are the mass and equatorial radius of the body, and $I=\Phi_{\rm rot}/(GM/R_{\rm eq})$.

\texttt{SPORT} provides a default method for flattening nonrotating input models that takes advantage of this pseudo-enthalpy, roughly following the approach described in \cite{Houdayer2023} and implemented in the code \texttt{RUBIS}. In particular, \texttt{SPORT} computes flattened interior models under the assumption that the relationship $\overline{P}_0=\overline{P}_0(\overline{\rho}_0)$ is conserved, where overlines indicate non-dimensionalizations in which $H_c=\rho_c=R_{\rm eq}=1$, and all three of these constants are (implicitly) allowed to vary.  In these units, changes in the central condensation of the rotating object manifest as changes in $\overline{G}=GR_{\rm eq}^2\rho_c/H_c$ and $\overline{M}=M/(\rho_cR_{\rm eq}^3)$. Dropping overlines and subscript $0$'s (for the remainder of this section only), \texttt{SPORT} applies the following iterative scheme to relax from nonrotating equilibria to rotationally flattened ones:
\begin{align}\label{eq:poik}
    \nabla^2\Phi_k&=4\pi G_k\rho_k,
\\
    M_k&=\int_V \rho_k{\rm d}V,
\\\label{eq:Hc}
    H_{c,k}
    &=\Phi_{{\rm eq},k}
    -\Phi_{c,k}
    + G_kM_kI_{\rm eq},
\\
    H_k&=1-\frac{1}{H_{c,k}}(\Phi_{k} - \Phi_{c,k} + G_kM_k I),
\\\label{eq:rht}
    \rho_{k+1}&=\rho(H_k),
\\\label{eq:Gk}
    G_{k+1}&=\frac{G_k}{H_{c,k}}.
\end{align}
Here subscripts $k$ and $k+1$ indicate subsequent iterations, while subscripts ${\rm eq}$ indicate surface, equatorial values of $\Phi$ and $I$. Equation \eqref{eq:Hc} follows from the requirement that the pseudo-enthalpy vanish at the surface \citep{Hachisu1986}. Lastly, Equation \eqref{eq:rht} indicates interpolation (or rather, approximation; see Section \ref{sec:aaa}) of the $k+1$'th density distribution from the $k$'th pseudo-enthalpy, using the function $\rho(H)$ inferred from the nonrotating model. Note that while the total mass and gravitational constant evolve (relative to $H_c$ and $\rho_c$) with each iteration, $I$ remains fixed as a function that is pre-specified in the (target) units with $G=M=R_{\rm eq}=1$. We find that this mixture of non-dimensionalizations (of the rotational potential in units with $G=M=R_{\rm eq}=1$, and all other quantities in units with $\rho_c=H_c=R_{\rm eq}=1$) leads to more rapid convergence.

\begin{figure*}
    \centering
    \includegraphics[width=\linewidth]{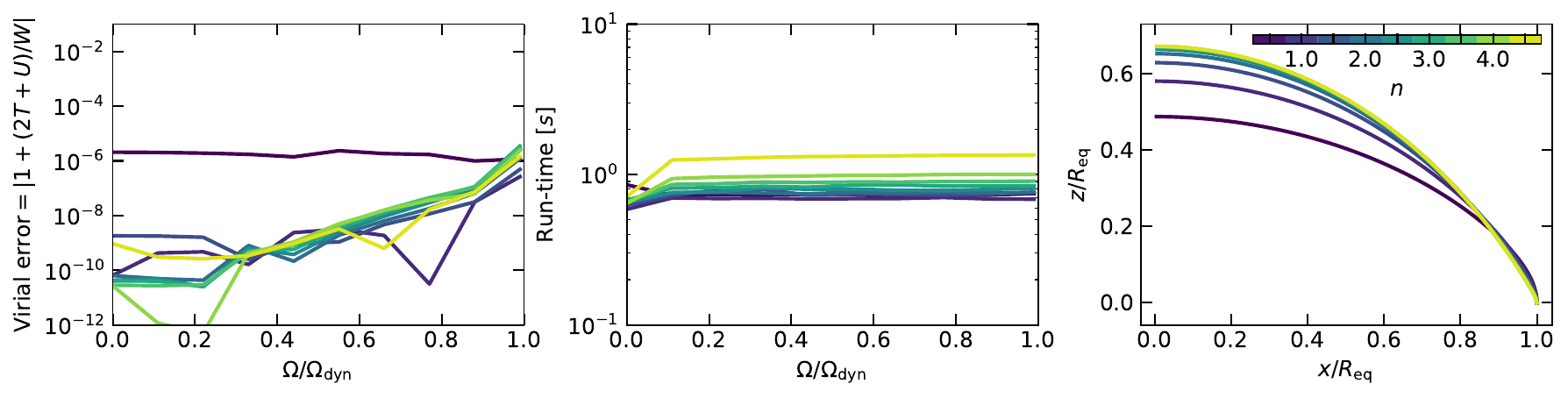}
    \caption{Virial errors (left) and run-times (center) for polytropic models constructed with the iteration scheme specified by Equations \eqref{eq:poik}-\eqref{eq:Gk}, with $N_s=40$ interior subdomains, $N_\zeta=16$ Gauss-Lobatto grid points in each subdomain, and $N_m=120$ Gauss-Legendre quadrature points in the upper half meridian. The righthand panel plots surface radii for models from each sequence with $\Omega=0.99\Omega_{\rm dyn}$. All calculations were performed on an NVIDIA Geforce RTX 3080 with 12GB of VRAM. \label{fig:rpoly}}
\end{figure*}

\texttt{JAX} parallelization and just-in-time compilation enables rapid calculations of flattened structures using this method. Figure \ref{fig:rpoly} shows the results of flattening calculations using our iterative scheme for polytropes with rigid rotation rates ranging from $0$ to $99\%$ of the dynamical frequency $\Omega_{\rm dyn}=[GM/R_{\rm eq}^3]^{1/2}$ for each model (note that $\Omega_{\rm dyn}$ in general differes from the critical ``break-up'' angular velocity, which is greater than $\Omega_{\rm dyn}$ for polytropes with indices $n\lesssim1$). Despite relatively large resolutions in both the quasi-radial and latitudinal directions \citep[and correspondingly small values of the virial error defined in ][and shown in the left panel]{Rieutord2016}, each flattening calculation took less than a second on a laptop grade GPU.

\begin{figure*}
    \centering
    \includegraphics[width=0.9\linewidth]{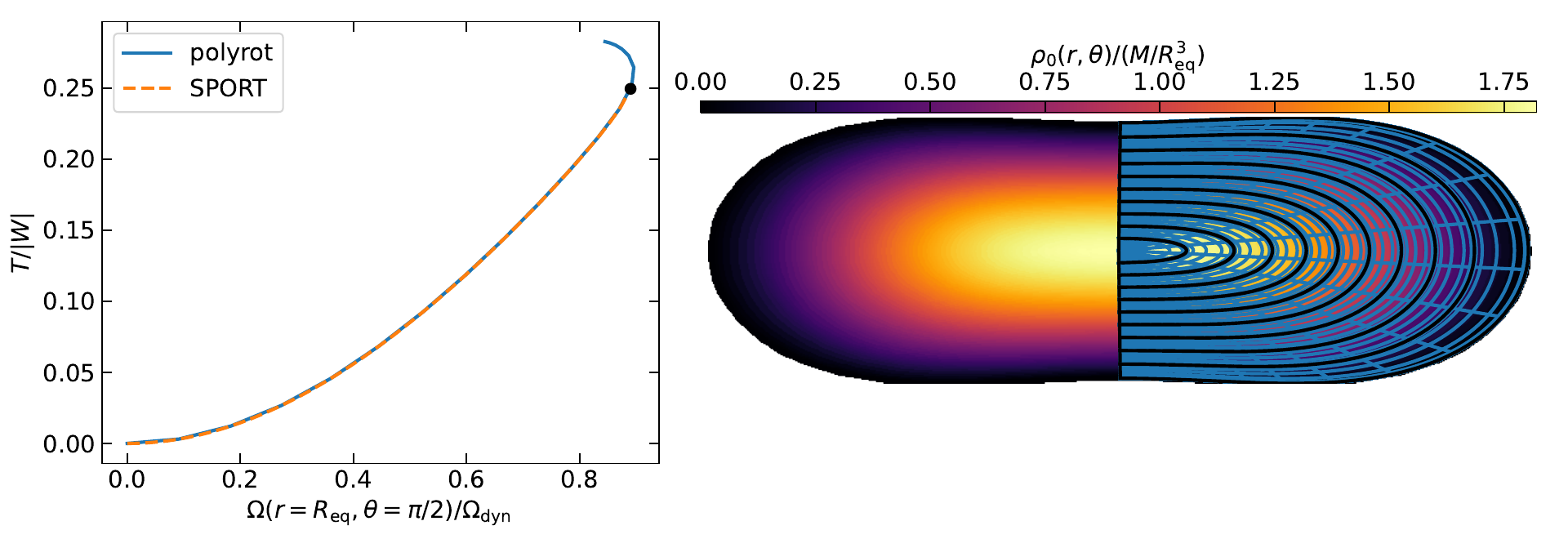}
    \caption{Left: ratio of kinetic to gravitational energy, plotted against the surface ratio of rotation rate to Keplerian rotation rate at the equator for a sequence of differentially rotating, $n=1$ polytropes with $\Omega=\Omega_c/[1 + (r\sin\theta/R_{\rm eq})^2]$. The orange dashed line shows the singly variate section of the sequence computed with the general flattening method used in \texttt{SPORT}, while the blue curve shows a sequence computed from the Lane-Emden equation considered in \citet{Dewberry2022}. Right: meridional cross-section of the background density for the model indicated by the black dot in the lefthand panel. \label{fig:diff}
}
\end{figure*}

The iterative scheme given by Equations \eqref{eq:poik}-\eqref{eq:Gk} also converges for equilibria with differential rotation rates given as a function of cylindrical radius $R=r\sin\theta$. Figure \ref{fig:diff} shows an example sequence of differentially rotating models with $\Omega/\Omega_{\rm dyn}=(\Omega_c/\Omega_{\rm dyn})/[1 + (r\sin\theta/R_{\rm eq})^2]$. As shown in the meridional cross section in the righthand panel, rapid deep rotation in this case produces a strongly depressed polar radius. Specifying the target rotation profile in units of the dynamical frequency during the flattening process precludes convergence to models with values of $\Omega_cR_{\rm eq}/H_c^{1/2}$ that correspond to multiple solutions with the same $\Omega_c/\Omega_{\rm dyn}$; in the case shown in Fig. \ref{fig:diff}, the models with ratios of kinetic to gravitational energy $T/|W|\gtrsim0.25$ are inaccessible. Models with such large values of $T/|W|$ are generally subject to ``bar-type'' instabilities \citep[e.g.,][]{Lai2001}, however, making them less viable as physical equilibria worth considering for the purposes of seismology.

In the current version of \texttt{SPORT} the gravitational potential in step \eqref{eq:poik} is computed by solving Poisson's equation in spherical polar coordinates, which are not suitable for models with discontinuities. For this reason, we also provide an interface to load models that have been pre-flattened using other codes, or for which centrifugal flattening will be ignored altogether.

\subsection{Functional approximation}\label{sec:aaa}
\texttt{SPORT} takes advantage of recent advances in functional approximation, replacing interpolation of select singly variate functions with rational approximations generated with the adaptive Antoulas–Anderson (AAA) algorithm \citep{Nakatsukasa2018}. The rational approximation of a function $f(x)$ can be written as
\begin{equation}
    r(x)
    =\sum_{i=0}^n\frac{\beta_if(x_i)}{x-x_i}\Bigg/
    \sum_{i=0}^n\frac{\beta_i}{x-x_i},
\end{equation}
where $x_i$ and $\beta_i$ are (non-unique) sets of $n+1$ ``support points'' and ``barycentric weights'' generated by the AAA algorithm. Once constructed, converged rational approximations can provide rapid evaluations of functions and their derivatives, at near machine precision. 

The construction of a AAA rational approximation itself involves repeated singular value decompositions of matrices of increasing size. \texttt{SPORT} includes implementations of the AAA algorithm using both \texttt{numpy} and the \texttt{JAX} primitive \texttt{jax.lax.scan}. The former is performant but incompatible with \texttt{JAX} transformations, while the latter is hindered by the requirement that arguments carried by \texttt{scan} maintain a fixed shape. However, we find that the accuracy afforded by rational approximations makes them worth using in some circumstances, particularly in cases where only one or a few functions need to be approximated. During flattening calculations, \texttt{SPORT} uses AAA rational approximations to evaluate thermodynamic quantities ($\overline{P}_0,\Gamma_1,\gamma_0,\overline{\rho}_0$) as functions of pseudo-enthalpy $\overline{H}$, and rotation profiles ($\Omega,I$) as a function of cylindrical radius. We also find that using poles and residues computed from AAA rational approximations can be helpful for identifying rough approximations to eigenmode frequencies (see Section \ref{sec:mode}).

\subsection{Coordinate mapping}\label{sec:coords}
Mode calculations in \texttt{SPORT} begin with a decomposition of the computational domain into  $N_s$ subdomains bounded by $N_s+1$ spheroidal surfaces $S_0(\theta),...,S_{N_s}(\theta)$ of constant pressure and density inferred from the background interior model. Inspired by \cite{Bonazzola1998} and \cite{Rieutord2016}, we construct a new spheroidal coordinate system $(\zeta,\theta,\phi)$ in which $\zeta$ takes on constant values on each subdomain boundary, and globally ranges from $\zeta=0$ at the star or planet's center to $1$ at its surface. Within the subdomain bounded by $S_i$ and $S_{i+1}$, $\zeta$ increases from $R_{p,i}/R_{\rm pol}$ to $R_{p,i+1}/R_{\rm pol}$, where $R_{p,i}=S_i(\theta=0,\pi)$ and $R_{\rm pol}$ are local and global polar radii (respectively). Throughout the distorted body, $\zeta$ and $\theta$ are related to spherical radius by the mapping
\begin{equation}\label{eq:map}
    r_i(\zeta,\theta)
    =S_i + \zeta R_{\rm pol} - R_{{\rm p},i} + (\Delta S_i-\Delta R_{{\rm p},i})h,
\end{equation}
where $\Delta S_i=S_{i+1}-S_i$, $\Delta R_{{\rm p},i}=R_{{\rm p},i+1}-R_{{\rm p},i}$, and $h$ is a dimensionless function of $\zeta$ that increases from $h(\zeta=R_{{\rm p},i}/R_{\rm pol})=0$, to $h(\zeta=R_{{\rm p},i+1}/R_{\rm pol})=1$ inside each subdomain. 

This constraint on the function $h$ is necessary to ensure that $r_i=S_i$ $(S_{i+1})$ at the inner (outer) subdomain boundaries, but it can otherwise be chosen to endow our coordinate mapping with advantageous properties. In particular, we seek a mapping with continuous first and second partial derivatives with respect to $\zeta$ and $\theta$. First, we stipulate that $h$ depend on $\zeta$ only through an auxiliary coordinate $x\in[1,-1]$ defined by
\begin{equation}
    x=1-\frac{2}{\Delta R_{{\rm p},i}}(\zeta R_{\rm pol}-R_{{\rm p},i}).
\end{equation}
Applying the chain rule to derivatives of $r_i$ specified by Equation \eqref{eq:map} then gives
\begin{align}
    \partial_\zeta r&=
    R_{\rm pol}\left[
        1 - 2\left(\frac{\Delta S_i}{\Delta R_{{\rm p},i}} - 1\right)h'
    \right],
\\
    \partial_\theta r
    &=\partial_\theta S_i
    +(
        \partial_\theta S_{i+1}
        -\partial_\theta S_i
    )h,
\\
    \partial_{\zeta\zeta} r
    &=4\left(\frac{R_{\rm pol}}{\Delta R_{{\rm p},i}}\right)^2
    \left(\Delta S -\Delta R_{{\rm p},i}\right)h'',
\\
    \partial_{\zeta\theta} r=\partial_{\theta\zeta}r
    &=-\frac{2R_{\rm pol}}{\Delta R_{{\rm p},i}}
    \left(
        \partial_\theta S_{i+1} 
        - \partial_\theta S_{i}
    \right)h',
\\
    \partial_{\theta\theta} r
    &=\partial_{\theta\theta} S_i
    +(
        \partial_{\theta\theta} S_{i+1}
        -\partial_{\theta\theta} S_i
    )h,
\end{align}
where primes denote differentiation with respect to $x$. Continuity of both the coordinate system and \emph{all} of its first and second derivatives between subdomains can then be obtained for a function $h$ that satisfies $h(x=1)=0$, $h(-1)=1$, and $h'(\pm1)=h''(\pm1)=0.$ Expanding $h=\sum_{n=0}^5c_nT_n(x)$ in  a series of Chebyshev polynomials $T_n(x)$, we find that the coefficients ${\bf c}=(1/256)[128,-150,0,25,0,-3]^T$ produce a function that exactly satisfies these conditions. Combining these coefficients with analytical expressions for the first six $T_n$ then produces
\begin{align}
    h(x)&=\frac{1}{16}(1 - x)^3(8 + 9x + 3x^2),
\\
    h'(x)&=-\frac{15}{16}(x^2-1)^2,
\\
    h''(x)&=\frac{15}{4}x(1 - x^2).
\end{align}
In addition to ensuring the continuity of $r_i$ and its derivatives between subdomains, the fact that $h'$ is strictly negative implies that $\partial_\zeta r>0$ (at least for an oblate body), which in turn is required for a non-singular mapping \citep{Rieutord2016}. The continuity of the second derivatives of this coordinate mapping contrasts with that presented in \cite{Rieutord2016}, which is discontinuous in $\partial_{\zeta\zeta}^2r$ (this is primarily relevant to viscous interface conditions; see Appendix \ref{app:visc}). The meridional cross-section in the righthand panel of Figure \ref{fig:diff} provides an example of coordinate meshes constructed from the flattened model using this mapping. Black lines illustrate subdomain interfaces, while the blue lines plot intra-subdomain nodes.

\subsection{Linear wave calculations}\label{sec:lwave}
Within each subdomain, \texttt{SPORT} expands the perturbations with azimuthal wavenumber $m$ in series of (quasi-)spherical harmonics:
\begin{align}\label{eq:exp1}
    \xi^\zeta
    &=\frac{1}{\partial_\zeta r}\sum_{\ell=\ell_{\rm min}}^\infty a_\ell Y_{\ell m},
\\
    \xi^\theta
    &=\frac{1}{r\partial_\zeta r}\sum_{\ell=\ell_{\rm min}}^\infty 
    \left(
        b_\ell\partial_\theta Y_{\ell m}
        - c_\ell{\rm i}D_\phi Y_{\ell m}
    \right),
\\
    \xi^\phi
    &=\frac{-{\rm i}}{r\partial_\zeta r\sin\theta}\sum_{\ell=\ell_{\rm min}}^\infty 
    \left(
        b_\ell{\rm i}D_\phi Y_{\ell m}
        - c_\ell\partial_\theta Y_{\ell m}
    \right),
\\
    \nabla\cdot\boldsymbol{\xi}
    &=\sum_{\ell=\ell_{\rm min}}^\infty \mathcal{D}_\ell Y_{\ell m},
\\\label{eq:exp5}
    \delta\Phi
    &=\sum_{\ell=\ell_{\rm min}}^\infty \Phi_\ell Y_{\ell m},
\end{align}
where $\xi^i$ are (contravariant) components of $\boldsymbol{\xi}$, the coefficients $a_n(\zeta),b_n(\zeta),c_n(\zeta),\mathcal{D}_n(\zeta),\Phi_n(\zeta)$ are $\zeta$-dependent functions to be determined, $D_\phi=\sin^{-1}\theta\partial_\phi$, and $Y_{nm}(\theta,\phi)$ are spherical harmonics of degree $n$ and order $m$, orthonormalized so that
\begin{equation}
    \langle Y_{\ell k},Y_{nm}\rangle
    =\int_0^{2\pi}\int_0^\pi Y_{\ell k}^*Y_{nm}\sin\theta{\rm d}\theta
    {\rm d}\phi
    =\delta_\ell^n\delta_k^m.
\end{equation}
Here $\delta_i^j$ is the Kronecker delta function. The series start at a minimum degree $\ell_{\rm min}\geq|m|$, and numerical tractability requires truncation at a maximum degree $\ell=\ell_{\rm max}$. Unless the background state involves north-south asymmetry, equatorial symmetry means that only $N_\ell=(\ell_{\rm max}-\ell_{\rm min})/2 + 1$ of the terms in these series are nonzero. 

Introducing these expansions into Equations \eqref{eq:lpoi}-\eqref{eq:EoMcxi}, multiplying by suitable test basis functions, and integrating over solid angles \citep[see, e.g.,][]{Reese2006} produces a set of $5N_\ell$ coupled ordinary differential equations in $\zeta$ (see Appendix \ref{app:proj} for details). \texttt{SPORT} uses pseudospectral collocation methods to discretize these equations, expanding $\zeta$-variable coefficients in their own series of $N_\zeta$ Cardinal basis functions associated with a $N_\zeta$-point Gauss-Lobatto grid \citep[see, e.g.,][]{Boyd2001}. In the presence of a wave driving force ${\bf f}_p$ that has been projected and evaluated on the same grid, this discretization of the projected differential equations produces set of $M=5N_\zeta N_\ell$ algebraic equations, which can be written in matrix form as
\begin{equation}\label{eq:matEoM}
    (\sigma^2{\bf A} + \sigma {\bf B} + {\bf C}){\bf X}
    \equiv  {\bf M}_\sigma{\bf X}
    ={\bf f},
\end{equation}
where ${\bf A},$ ${\bf B},$ and ${\bf C}$ are $M\times M$ matrices that are real (complex)-valued in the absence (presence) of wave attenuation (see Section \ref{sec:diss}), and ${\bf X}=[Y_0,...,Y_{N_\ell}]^T\in\mathds{C}^M,$ $Y_n=[a_n(\zeta),b_n(\zeta),c_n(\zeta),\mathcal{D}_n(\zeta),\Phi_n(\zeta)]$ is a state vector describing the wave solution.

The product $N_\zeta N_\ell$ rapidly blows up computational expense (in terms of both memory and run-time) for solutions involving short wavelength structure. \texttt{SPORT} defrays these costs with its domain decomposition. Holding $N_\zeta$ at a fixed, relatively low value (typically $6-16$) across subdomains, the number of subdomains $N_s$ is instead increased to resolve short wavelength solutions. In a given subdomain bounded by $\zeta_i\leq\zeta\leq\zeta_{i+1}$, \texttt{SPORT} solves the $4N_\ell+1$ boundary value problems
\begin{align}\label{eq:lsol0}
    {\bf M}_\sigma {\bf P}_i&={\bf f},
    &a_\ell|_{\zeta_i,\zeta_{i+1}}
    =\Phi_\ell|_{\zeta_i,\zeta_{i+1}}=0,\forall \ell,
\\\label{eq:lsol1}
    {\bf M}_\sigma {\bf L}_{i1k}&=0,
    &a_k|_{\zeta_i}=\delta_{\ell k},
    \hspace{1em}
    a_\ell|_{\zeta_{i+1}}
    =\Phi_{\ell}|_{\zeta_i}
    =\Phi_{\ell}|_{\zeta_{i+1}}=0,\forall\ell,
\\
    {\bf M}_\sigma {\bf R}_{i1k}&=0,
    &a_k|_{\zeta_{i+1}}=\delta_{\ell k},
    \hspace{1em}
    a_\ell|_{\zeta_i}
    =\Phi_\ell|_{\zeta_i}
    =\Phi_\ell|_{\zeta_{i+1}}=0,\forall\ell,
\\
    {\bf M}_\sigma {\bf L}_{i2k}&=0,
    &\Phi_{k}|_{\zeta_i}=\delta_{\ell k},
    \hspace{1em}
    a_\ell|_{\zeta_i}
    =a_\ell|_{\zeta_{i+1}}
    =\Phi_\ell|_{\zeta_{i+1}}=0,\forall\ell,
\\\label{eq:lsol4}
    {\bf M}_\sigma {\bf R}_{i2k}&=0,
    &\Phi_k|_{\zeta_{i+1}}=\delta_{\ell k},
    \hspace{1em}
    a_\ell|_{\zeta_i}
    =a_\ell|_{\zeta_{i+1}}
    =\Phi_\ell|_{\zeta_i}=0,\forall\ell,
\end{align}
where $k$ ranges from $\ell_{\rm min}$ to $\ell_{\rm max}$. This combination of one solution to the inhomogeneous problem with homogeneous Dirichlet boundary conditions, and $4N_\ell$ solutions to the homogeneous problem with inhomogeneous Dirichlet boundary conditions can be computed purely locally. They constitute discrete boundary Green's functions \citep{Boyd2001}, which can be combined to produce the overall solution to the global boundary value problem within subdomain $i$:
\begin{equation}\label{eq:eXp}
    {\bf X}_i
    ={\bf P}_i
    +\sum_{k=\ell_{\rm min}}^{\ell_{\rm max}}
    \sum_{q=1}^2(A_{iqk}{\bf L}_{iqk} + A_{i+1,qk}{\bf R}_{iqk}),
\end{equation}
where $A_{iq\ell}$ are $2(N_s+1)N_\ell$ amplitudes that can in turn be determined by enforcing physical interface conditions. Across each subdomain interface, continuity of the fluid deformation, pressure, gravitational potential, and potential gradient lead to the matching conditions \citep{Reese2021}
\begin{align}\label{eq:xzcty}
    [{\xi}^{\zeta}]^{\pm}&=0,
\\\label{eq:phcty}
    [\delta\Phi]^{\pm}&=0,
\\\label{eq:Dpcty}
    [\Gamma_1(\nabla\cdot\boldsymbol{\xi})]^{\pm}&=0,
\\\label{eq:pgcty}
    \left[
        \partial_\zeta\delta\Phi
        +\frac{4\pi G r^2(\partial_\zeta r)^2}{r^2 + (\partial_\theta r)^2}
        \rho_0\xi^{\zeta}
    \right]^{\pm}
    &=0,
\end{align}
where $[Q]^{\pm}$ indicates the difference in a quantity $Q$ above ($+$) and below ($-$) the boundary $\zeta_i$ between subdomains $i-1$ and $i$. The sharing of amplitudes between subdomain $i$ and $i+1$ in Equation \eqref{eq:eXp} implicitly enforces Equations \eqref{eq:xzcty} and \eqref{eq:phcty}. Equations \eqref{eq:Dpcty} and \eqref{eq:pgcty} then lead to the additional constraints
\begin{align}\label{eq:Deqn}
    \sum_{k,q}\left[
        D_{i-1,\ell}^{qkL}A_{i-1,qk}
        +(D_{i-1,\ell}^{qkR} - D_{i\ell}^{qkL})A_{iqk}
        -R_{i\ell}^{qkR}A_{i+1,qk}
    \right]
    &=D_{i\ell}^p - D_{i-1,\ell}^p,
\\\label{eq:Peqn}
    \sum_{k,q}\left[
        P_{i-1,\ell}^{qkL}A_{i-1,qk}
        +(P_{i-1,\ell}^{qkR} - P_{i\ell}^{qkL})A_{iqk}
        -P_{i\ell}^{qkR}A_{i+1,qk}
    \right]
    &=P_{i\ell}^p - P_{i-1,\ell}^p,
\end{align}
where superscripts $q$ and $k$ indicate the family of local solutions identified by Equations \eqref{eq:lsol1}-\eqref{eq:lsol4}, superscript $p$ identifies solutions to Equation \eqref{eq:lsol0}, superscripts $L$ and $R$ indicate whether inhomogeneous boundary conditions have been applied at the inner or outer quasiradial boundaries, subscripts $i$ again indicate subdomain, and
\begin{align}
    D_{i\ell}^{qkj}
    &=\int_0^{2\pi}\int_0^\pi Y_{\ell m}^*
    \Gamma_1(\nabla\cdot\boldsymbol{\xi}_i^{qkj})|_{\zeta_i}
    \sin\theta{\rm d}\theta{\rm d}\phi,
\\
    P_{i\ell}^{qkj}
    &=\partial_\zeta\Phi_{i\ell}^{qkj}|_{\zeta_i}
    +\int_0^{2\pi}\int_0^\pi Y_{\ell m}^*
    \left(
        \frac{4\pi G r^2(\partial_\zeta r)^2}{r^2 + (\partial_\theta r)^2}
        \rho_0\xi^{\zeta,qkj}_i
    \right)\Bigg|_{\zeta_i}
    \sin\theta{\rm d}\theta{\rm d}\phi,
\end{align}
for $j=L,R$ are projections onto a spherical harmonic of degree $\ell$ along the boundary $\zeta_i$.

Equations \eqref{eq:Deqn}-\eqref{eq:Peqn} provide only $2N_\ell(N_s-1)$ constraints for $2N_\ell(N_s+1)$ unknowns; global boundary conditions provide the additional $4N_\ell$ constraints. In models extending to $\zeta=r=0$, \texttt{SPORT} applies regularity conditions to the displacement and gravitational potential perturbation at the origin, requiring that $a_\ell=\ell b_\ell/R_{\rm pol}$ and $\Phi_\ell=0$ at the origin. At the surface of models with a finite surface pressure, the condition that the Lagrangian pressure perturbation vanish leads to the condition that $\nabla\cdot\boldsymbol{\xi}=0$. Additionally, \texttt{SPORT} requires that $\delta\Phi$ vanish as $r\rightarrow\infty$, by matching it to a vacuum solution to Laplace's equation computed (in spheroidal coordinates) in the external vacuum.

Once local solutions have been computed for every subdomain (a process that is completed using the composition of the \texttt{JAX} transformations \texttt{vmap} and/or \texttt{scan}; see Section \ref{sec:perf}), Equations \eqref{eq:Deqn}-\eqref{eq:Peqn} produce a block-tridiagonal system of algebraic equations that can be solved relatively cheaply using Thomas iteration. Equation \eqref{eq:eXp} then provides the recipe for global solutions to the driven wave boundary value problem.

\subsection{Perturbing tidal force}\label{sec:tides}
Direct calculation of tidally driven waves provides the primary use case for the calculations described in Section \ref{sec:lwave}. 
A massive external perturber (of mass $M'$) imposes the tidal force ${\bf f}_{\rm tide}=-\nabla U$, where $U$ is a potential that
can be expanded in the non-rotating frame centered on the perturbed body as
\begin{equation}
    U=\sum_{n=2}^\infty
    \sum_{m=-n}^n
    \sum_{k=-\infty}^\infty
    U_{nmk}
    \left(\frac{r}{R_{\rm eq}}\right)^n
    Y_{nm}(\theta,\phi)
    \exp[-\text{i}k\Omega_{\rm orb}t].
\end{equation}
Here $\Omega_{\rm orb}=[G(M+M')/a^3]^{1/2}$, where $a$ is the orbital semimajor axis, and $U_{nmk}$ are coefficients
that depend on orbital parameters \cite[e.g.,][]{Ogilvie2014}. In linear theory, the overall fluid response to tidal
driving can be constructed from tidal flows induced by potentials with the simpler form 
\begin{equation}\label{eq:Utide}
    U=A
    \left(
        \frac{r}{R_{\rm eq}}
    \right)^{\ell_t} 
    Y_{\ell_t m}
    \exp[-{\rm i}\sigma_t t],
\end{equation}
where $A$ is an amplitude, $\sigma_t$ a tidal frequency, $\ell_t$ the harmonic degree of the perturbing potential. \texttt{SPORT} computes tidal waves driven by potentials with the latter form, under the assumption that the tide has the same harmonic time dependence as the tidal force. Appendix \ref{app:ftide} describes the projection of the tidal force in spheroidal coordinates.

\subsection{Frictional and viscous dissipation}\label{sec:diss}
In the absence of wave attenuation, resonances between tidal frequencies $\sigma_t$ and the natural oscillation frequencies of normal modes (see Section \ref{sec:mode}) produce an infinite response. In the presence of an interior boundary, the inviscid problem is more generally ill-posed for frequencies $\leq|2\Omega|$ \cite[e.g.,][]{Ogilvie2004}. \texttt{SPORT} allows for the specification of either frictional or viscous damping forces to regularize solutions in either case.

The frictional damping force supported is ${\bf f}_{\rm fric}=-\gamma\delta{\bf v}$, where $\gamma>0$ is a frictional damping rate, and 
\begin{equation}
    \delta {\bf v}
    =\partial_t\boldsymbol{\xi} 
    +{\bf u}_0\cdot\nabla \boldsymbol{\xi}
    - \boldsymbol{\xi}\cdot\nabla{\bf u}_0
    =-{\rm i}\omega \boldsymbol{\xi}
    -r\sin\theta(\boldsymbol{\xi}\cdot\nabla\Omega)\hat{\boldsymbol{\phi}}
\end{equation}
is the Eulerian perturbation to the fluid velocity. The form adopted for ${\bf f}_{\rm fric}$ is particularly simple to implement in rigidly rotating objects, since it simply adds a term ${\rm i}\sigma\gamma{\bf A}$ to the lefthand side of the matrix equation \eqref{eq:matEoM} (see Appendix \ref{app:fric}). Differential rotation introduces additional boost and gradient terms.

The viscous force is given by ${\bf f}_{\rm visc}=\rho_0^{-1}\nabla\cdot\boldsymbol{\tau}$, where the viscous stress tensor associated with (dynamic) shear and bulk viscosities $\mu_s$ and $\mu_b$ can be written as
\begin{equation}\label{eq:tau}
    \boldsymbol{\tau}
    =\mu_s[\nabla\delta{\bf v} + (\nabla\delta{\bf v})^T] 
    + \left(\mu_b - \frac{2}{3}\mu_s\right)(\nabla\cdot\delta{\bf v})\mathds{1}.
\end{equation}
Viscous dissipation is more complicated to implement in spheroidal coordinates than frictional damping, and nonzero shear viscosity also introduces the need for additional boundary and interface conditions. Appendix \ref{app:visc} details the implementation included in \texttt{SPORT}, which currently supports bulk viscosities for both rigidly and differentially rotating models, but limits shear viscosities to rigid rotators. 

\subsection{Normal mode calculations}\label{sec:mode}
\texttt{SPORT} also computes normal mode solutions to the eigenvalue problem posed by oblate, rotating bodies in the absence of an external force. To compute normal modes with unknown frequencies and a vanishing driving term in Equation \eqref{eq:EoMcxi}, \texttt{SPORT} first rewrites the matrix Equation \eqref{eq:matEoM} within each subdomain $i$ as
\begin{equation}
    \left[
        \begin{matrix}
           {\bf B}_i & {\bf C}_i \\ {\bf I} & {\bf 0}
        \end{matrix}
    \right]
    \left[
        \begin{matrix}
           \sigma {\bf x}_i \\ {\bf x}_i
        \end{matrix}
    \right]
    =\sigma\left[
        \begin{matrix}
            -{\bf A}_i & {\bf 0} \\ {\bf 0} & {\bf I}
        \end{matrix}
    \right]
    \left[
        \begin{matrix}
           \sigma {\bf x}_i \\ {\bf x}_i
        \end{matrix}
    \right],
\end{equation}
where ${\bf I}$ is the identity. Re-writing this linearization of the quadratic eigenvalue problem as $\hat{{\bf L}}\hat{\bf x}=\sigma\hat{{\bf R}}\hat{\bf x},$ where $\hat{\bf x}=[\sigma{\bf x},{\bf x}]^T$, we incorporate ``shift-inverted'' solves into an iterative method. Given a target search eigenvalue $\sigma_s$, \texttt{SPORT} iteratively solves the shifted system $(\hat{\bf L}-\sigma_s \hat{\bf R})\hat{\bf x}_{j+1}=\hat{\bf R}\hat{\bf x}_j$ using the same domain-decomposed method as in the case of driven waves, for $j=0,...,N_k-1$ and $\hat{\bf x}_0$ taken as an initially random vector. Orthogonalizing the solutions from these shifted solves produces a Krylov subspace of dimension $N_k,$ which can be used to compute Rayleigh-Ritz approximations to normal modes with frequencies close to $\sigma_s$ \citep[e.g.,][]{Stewart2001}.

The fact that the search frequency $\sigma_s$ remains fixed during this process means that the $4N_sN_\ell$ local solutions to the homogeneous boundary value problems \eqref{eq:lc2}-\eqref{eq:lc5} only need to be computed once, at the beginning of Krylov subspace construction. Additionally, on devices with sufficient memory, LU-decompositions or inversions of the local system matrices computed in the process of calculating these solutions can be reused to compute the remaining $N_s$ solutions to the inhomogeneous boundary value problem \eqref{eq:lc1} needed for each shift-inverted solve. \texttt{SPORT} provides access to both options, as well as an option that uses \texttt{jax.lax.scan} to reduce memory overhead by computing the inhomogeneous solution from scratch in each subdomain. We also provide both a rudimentary implementation of a Krylov-Schur decomposition in native \texttt{JAX}, and the option to pass a jitted shift-inversion operator to the Arnoldi method implemented in \texttt{scipy.sparse.linalg.eigs}. The former option can be passed through other \texttt{JAX} transformations, but lacks the maturity of the \texttt{arpack-ng} codebase wrapped by \texttt{scipy}. 

Identifying appropriate target frequencies $\sigma_s$ can pose a substantial difficulty, particularly for 2D eigenproblems. Discretized matrices built for a given combination of resolutions $N_s,$ $N_\zeta$, and large $N_\ell$ will invariably possess a large number of spurious eigenmodes that are numerical but not physical solutions. Spurious modes that are not spectrally converged (i.e., solutions with large $\ell=\ell_{\rm max}$ coefficients, or grid-scale oscillations in $\zeta$) are straightforward to reject, but their very existence poses a barrier to iterative methods. Target frequencies must be chosen carefully to ensure that the desired physical modes can be found without wading through a sea of spurious ones. 

The simplest approaches are to begin from a non-rotating model and track modes through adiabatic changes in $\Omega$, or to perform a grid search across a range of frequencies. Both of these approaches are feasible with the numerical methods described in this paper, but computationally expensive. As a third alternative, candidate frequencies can be estimated using poles computed from AAA approximations of ``randomly scalarized resolvents'' \citep{Bruno2026}. In this approach, the AAA algorithm (see Section \ref{sec:aaa}) is used to approximate the function $f(\sigma)={\bf u}^*{\bf M}_\sigma^{-1}{\bf v},$ where ${\bf M}_\sigma$ is the (global) matrix operator from Equation \eqref{eq:matEoM}, and ${\bf u},$ ${\bf v}$ are random vectors. The poles computed from this rational approximation then provide estimates for the resonant values of $\sigma$ at which ${\bf M}_\sigma {\bf e}_\sigma=0$ for some eigenvector ${\bf e}_\sigma.$ \texttt{SPORT} provides functions both for computing randomly scalarized resolvents, and for using these calculations to identify target frequencies by incorporating AAA approximation into the adaptive search algorithm described in \citet{Bruno2026}.

\section{Examples}\label{sec:ex}
This section presents representative \texttt{SPORT} calculations of both free oscillation modes and tidally driven waves, computed for a variety of polytropic and more realistic interior models. The examples included in this non-exhaustive selection have been chosen to either demonstrate agreement with previous results, or to highlight capabilities extending beyond the reach of one-dimensional oscillation codes.

\begin{figure*}
    \centering
    \includegraphics[width=\textwidth]{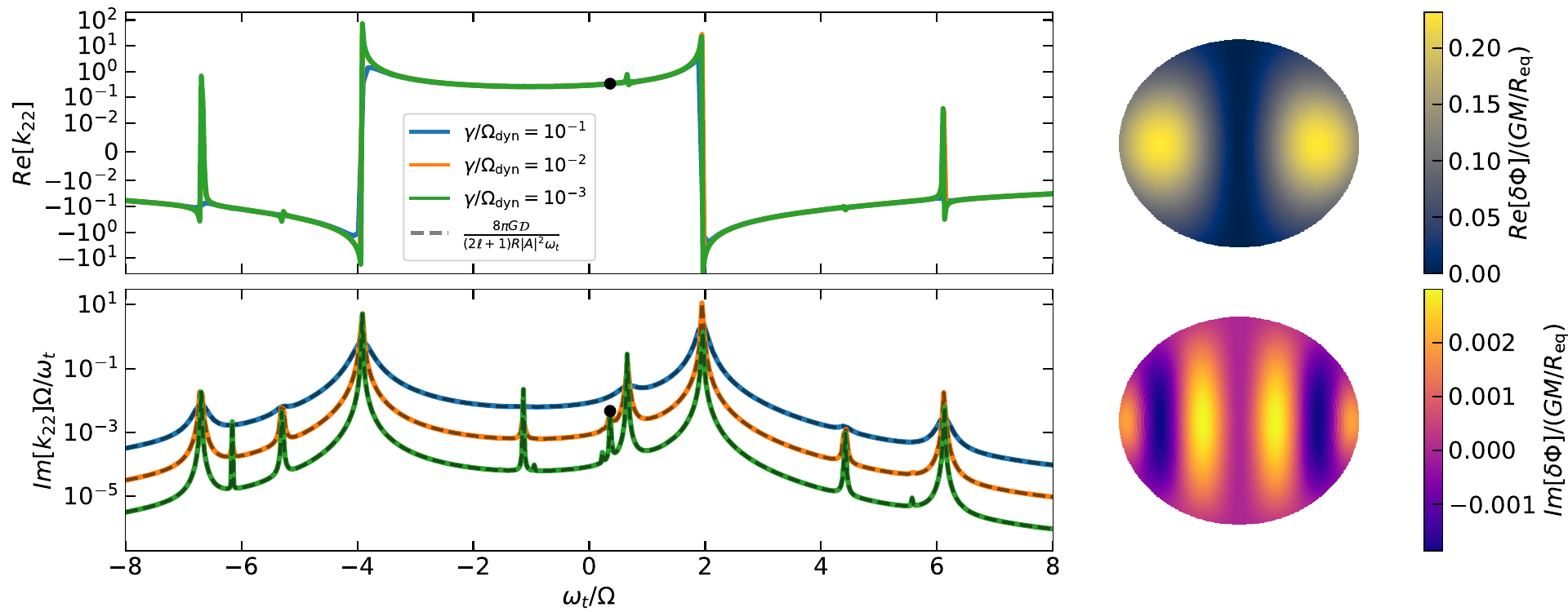}
    \caption{Left: real (top) and imaginary (bottom) parts of tidal Love numbers as a function of rotating frame tidal frequency for an isentropic $n=1.5$ polytrope with $\Omega/\Omega_{\rm dyn}=0.5$ and frictional damping coefficients $\gamma\Omega_{\rm dyn}=0.1,0.01,0.001$, by the force associated with an $\ell=m=2$ tidal potential. While the colored curves in the bottom left panel are measured from the gravitational potential, the black dashed curves are computed independently from the time-averaged dissipation rate. Right: cross-sections of the real (top) and imaginary (bottom) components of the gravitational potential perturbation calculated at the tidal frequency indicated by the black dots. \label{fig:n15frict}}
\end{figure*}

\subsection{Isentropic polytropes}\label{sec:isen}
\begin{figure*}
    \centering
    \includegraphics[width=\textwidth]{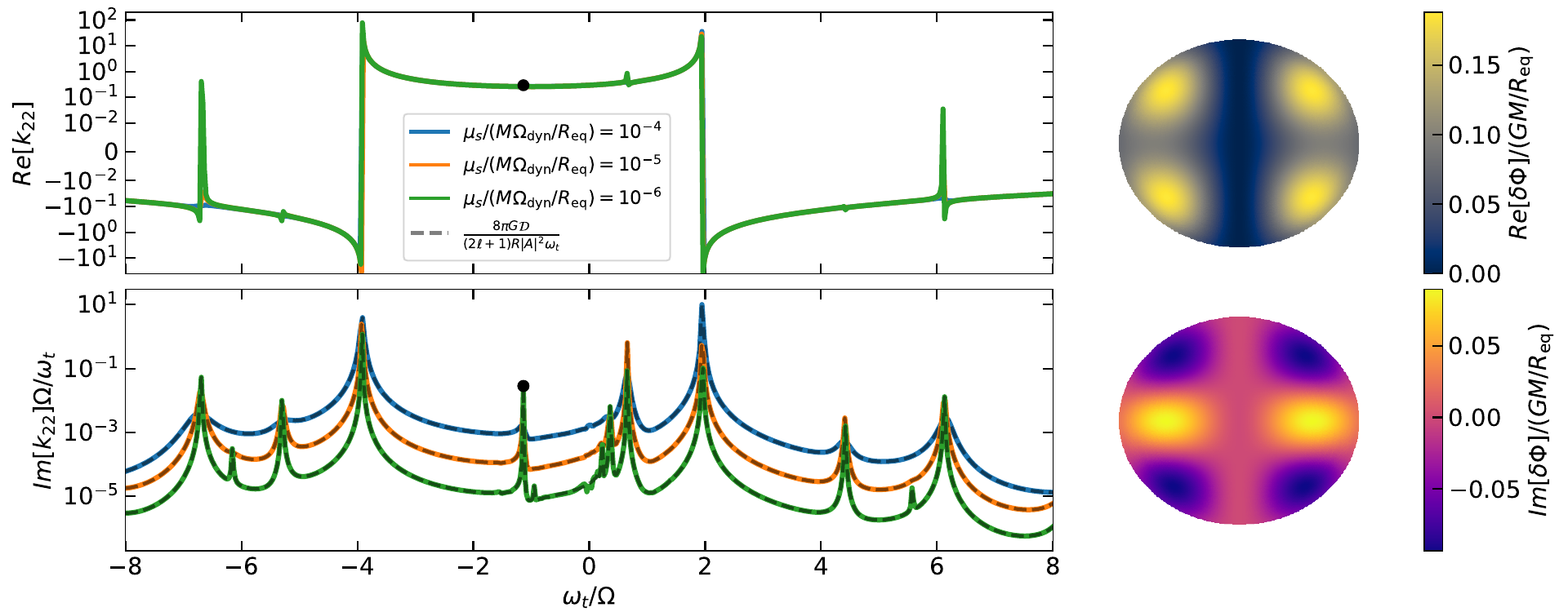}
    \caption{Same as Figure \ref{fig:n15frict}, but for tidal calculations with constant values of the dynamic shear viscosity $\mu_s$ introduced in Section \ref{sec:diss}. \label{fig:n15visct}}
\end{figure*}

Figure \ref{fig:n15frict} illustrates \texttt{SPORT} calculations of tidally driven waves in an isentropic polytropic model with $n=1.5,$ $\Gamma_1=5/3$, a rigid rotation rate of $\Omega/\Omega_{\rm dyn}=0.5$, and varying frictional damping coefficients $\gamma$. The righthand cross-sections show the meridional ($r,\theta$) structure of the real and imaginary parts of the gravitational potential perturbation driven at the (rotating frame) tidal frequency $\omega_t=\sigma_t-2\Omega\simeq0.4\Omega$ indicated by the black dot, in the case with $\gamma/\Omega_{\rm dyn}=10^{-3}$. The lefthand panels plot real and imaginary parts of tidal Love numbers defined as $k_{22}=\Phi_{2,s}/A$, where $A$ is the amplitude of a purely $\ell_t=2$ tidal potential with the form given by Equation \eqref{eq:Utide}, and $\Phi_{2,s}=\Phi_2 (R_{\rm out}/R_{\rm eq})^3$ is the $\ell=m=2$ component in an exterior spherical harmonic expansion of the tidally driven gravitational potential (the factor involving the radius $R_{\rm out}$ of the outermost spherical domain translates the coefficient $\Phi_2$ from Equaton \ref{eq:exp5} from spheroidal coordinates to spherical). This definition of a Love number, which is not the only option for oblate objects \citep[see, e.g.,][]{Wahl2017,Dewberry2021}, satisfies the relationship
\begin{equation}
    {\rm Im}[k_{22}]=\frac{8\pi G D}{5R_{\rm eq}|A|^2\omega_t},
\end{equation}
where $D$ is the time-averaged tidal energy dissipation rate \citep{Ogilvie2013}. For the frictional damping adopted in Figure \ref{fig:n15frict}, this damping rate is given by
\begin{equation}\label{eq:gD}
    D=\frac{1}{2}\int_V\rho_0\gamma\omega_t^2|\boldsymbol{\xi}|^2{\rm d}V.
\end{equation}
The colored solid curves in Figure\ref{fig:n15frict} plot calculations of ${\rm Im}[k_{22}]$ computed independently from the gravitational potential; black dashed curves plot the result of the dissipation integral from Equation \eqref{eq:gD}.
Figure \ref{fig:n15visct} plots comparable calculations for tidally driven waves in an isentropic fluid that are instead damped by a constant shear viscosity $\mu_s$. In this case, the time-averaged dissipation rate is instead given by
\begin{equation}
    D=\int_V\mu_s|\delta{\bf S}|^2{\rm d}V,
    \hspace{1em}
    \delta{\bf S}
    =\frac{1}{2}\left[
        \nabla\delta{\bf v} 
        + (\nabla\delta{\bf v})^T
        - \frac{2}{3}(\nabla\cdot\delta{\bf v})\mathds{1}
    \right].
\end{equation}
In both Figure \ref{fig:n15frict} and Figure \ref{fig:n15visct}, the agreement between the imaginary part of the gravitational potential and the dissipation rate computed from the Lagrangian displacement speak to the self-consistency of the tidal wave calculations. In Figure \ref{fig:n15visct} this agreement falters near values of $\omega_t\sim0$ for the (rotating-frame) tidal frequency, where ${\rm Im}[k_{22}]$ must approach zero to maintain a positive definite frame-independent dissipation rate \cite{Ogilvie2013}. Scaling by $\omega_t\rightarrow0$ in the bottom panel of Figure \ref{fig:n15visct} exaggerates the extent of this error, since it leads to the division of one small number (${\rm Im}[k_{22}]$) by another ($\omega_t$). In any case, we find that agreement between calculations of ${\rm Im}[k_{22}]$ from the gravitational potential and from the time-averaged dissipation rate can be reduced by increasing the number of radial subdomains close to the surface of the model.

\begin{figure*}
    \centering
    \includegraphics[width=\textwidth]{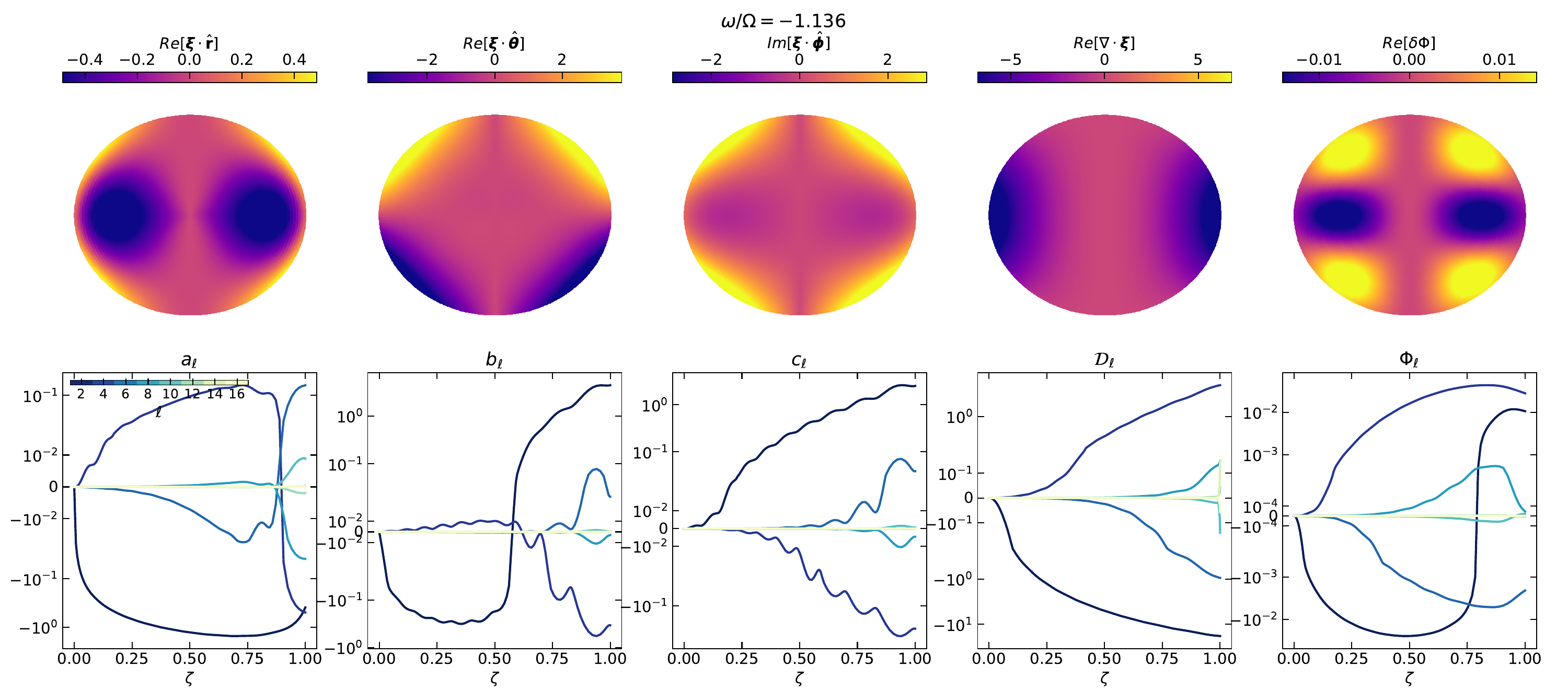}
    \caption{Top: meridional cross-sections showing the spatial eigenfunction for the longest wavelength, retrograde, $m=2$ inertial oscillation mode intrinsic to an isentropic ($n=1.5$) polytrope with $\Omega=0.5\Omega_{\rm dyn}$. Bottom: $\zeta$-profiles for the harmonic coefficients appearing in Equations \eqref{eq:exp1}-\eqref{eq:exp5}, for degrees increasing from $\ell=2$ (dark blue) to $\ell=16$ (off-white). \label{fig:n15rim}}
\end{figure*}

\begin{figure*}
    \centering
    \includegraphics[width=\textwidth]{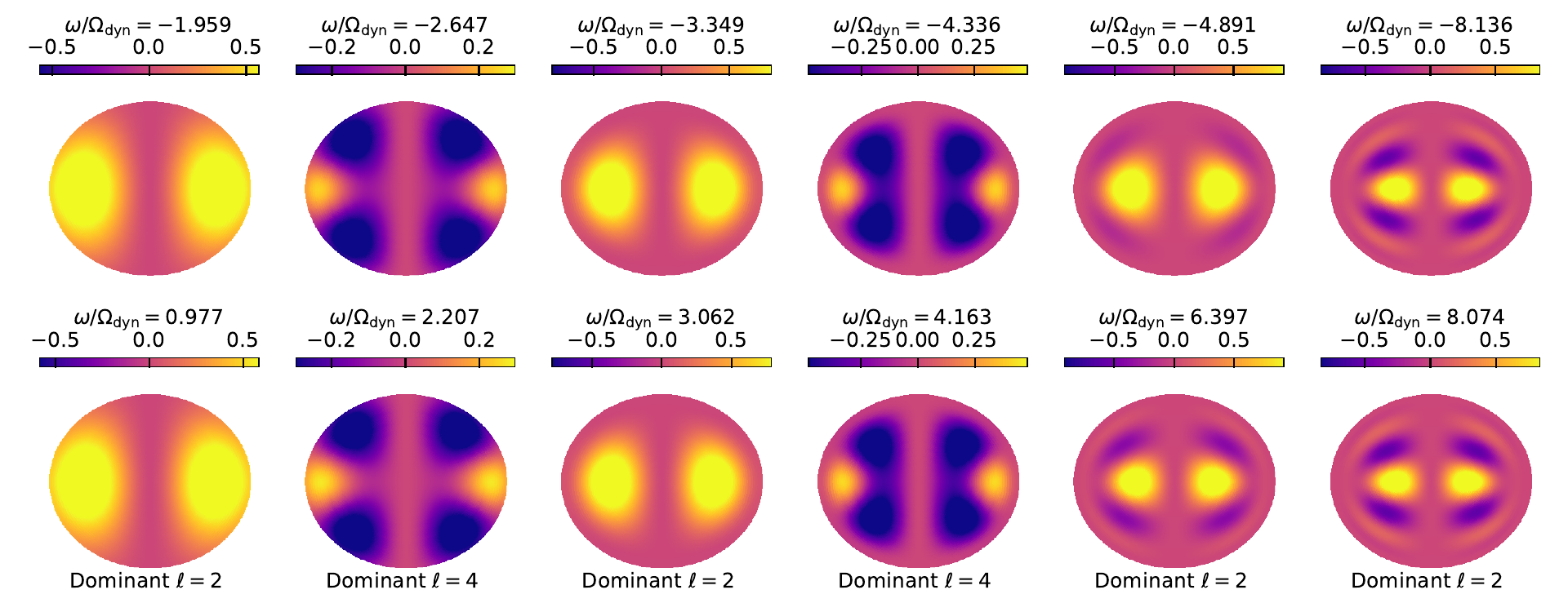}
    \caption{Gravitational perturbations for low-degree fundamental and acoustic oscillations, computed for an $n=1.5,\Gamma_1=5/3,\Omega=0.5\Omega_{\rm dyn}$ polytrope. \label{fig:n15spec}}
\end{figure*}

The imaginary parts of the gravitational potentials shown in the bottom righthand cross-sections of Figures \ref{fig:n15frict} and \ref{fig:n15visct} reveal the structure of inertial oscillation modes \citep[e.g.,][]{Wu2005,Braviner2014}, the resonant driving of which is responsible for the peaks that manifest at frequencies $|\omega_t|\leq2\Omega$ in the imaginary parts of the tidal Love numbers. Figure \ref{fig:n15rim} demonstrates the complete eigenfunction for one of these inertial modes, computed as a free oscillation mode using the approach described in Section \ref{sec:mode}. The cross-sections in the top panels illustrate the $(r,\theta)$ structure of the (unit spherical) components of the Lagrangian displacement vector $\boldsymbol{\xi}$, $\nabla\cdot\boldsymbol{\xi}$, and the potential perturbation $\delta\Phi$, under the normalization $\int_V\rho_0|\boldsymbol{\xi}|^2{\rm d}V=1$ \citep[note that the modes of rotating models are not orthogonal under this inner product;][]{Schenk2001}. For resolved calculations in \texttt{SPORT}, these quantities are independent of the domain decomposition and coordinate mapping adopted for the underlying equilibrium model. In contrast, the bottom panels plot the $\zeta$-profiles of spectral coefficients that \emph{do} depend on the number and extent of the quasi-radial subdomains used to construct coordinate systems with the form described in Section \ref{sec:coords}. The $\zeta$-dependence of the coefficients $b_\ell$ and $c_\ell$ show particularly clear oscillations that change with the choice of $N_s$, but which have no impact on the overall solution's dependence on spherical radius and colatitude (since these oscillations asre compensated by similar oscillations in $\partial_\zeta r$ and $\partial_\theta r$).

Figure \ref{fig:n15spec} illustrates the gravitational perturbations of a broader selection of low-degree fundamental and acoustic oscillations, computed for the same isentropic polytrope as the inertial mode and tidal waves shown in Figures \ref{fig:n15frict}-\ref{fig:n15rim}. The modes in this Figure were computed by first identifying promising target frequencies from randomly scalarized resolvent poles estimated through AAA approximation, before applying the iterative method described in Section \ref{sec:mode}. We find that this process is expedited by computing randomly scalarized resolvents with truncation at a lower spherical harmonic degree than the intended $\ell_{\rm max}.$ This reduces the numerical cost of the resolvent calculations themselves, as well as the number of frequencies identified for higher degree modes that will be unresolved at the desired $\ell_{\rm max}.$ The approximate eigenfrequencies computed as AAA poles are less accurate with a stricter truncation, but still close enough for rapid convergence of the Krylov subspace method. 

\subsection{Stably stratified interiors}\label{sec:strat}
\begin{figure*}
    \centering
    \includegraphics[width=\textwidth]{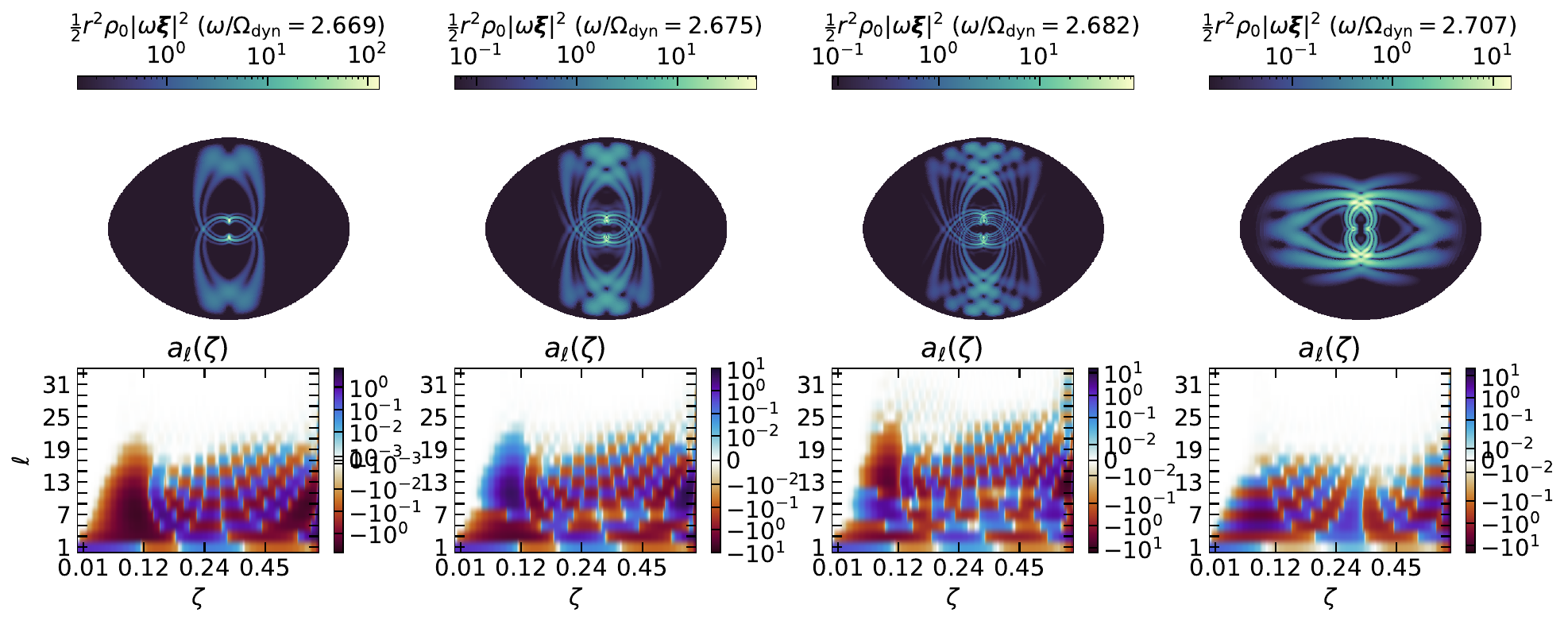}
    \caption{Distributions of kinetic energy density \citep[scaled by $r^2$, following ][]{Takata2013} and spectral coefficient amplitudes $a_\ell$ for $m=0$ rosette mode oscillations computed from an $n=3$, $\Gamma_1=5/3$ polytrope with $\Omega=0.8\Omega_{\rm dyn}$. \label{fig:n3ros}}
\end{figure*}

Figure \ref{fig:n3ros} plots modes from an $n=3,$ $\Gamma_1=5/3$ polytrope that, unlike the isentropic $n=1.5$ polytropes discussed in the previous subsection, is stably (rather than neutrally) stratified throughout its interior. In this case, the combined influences of buoyancy and rotation (in this case at $\sim80\%$ of break-up) strongly modify gravito-inertial oscillations to produce ``rosette modes,'' whose names reference the rosette patterns traced by their distributions of kinetic energy density. \texttt{SPORT} calculations of these oscillations both with and without centrifugal flattening produce frequencies and eigenfunctions that match the values reported in previous work \citep{Ballot2012,Takata2013}. 

\begin{figure*}
    \centering
    \includegraphics[width=0.7\textwidth]{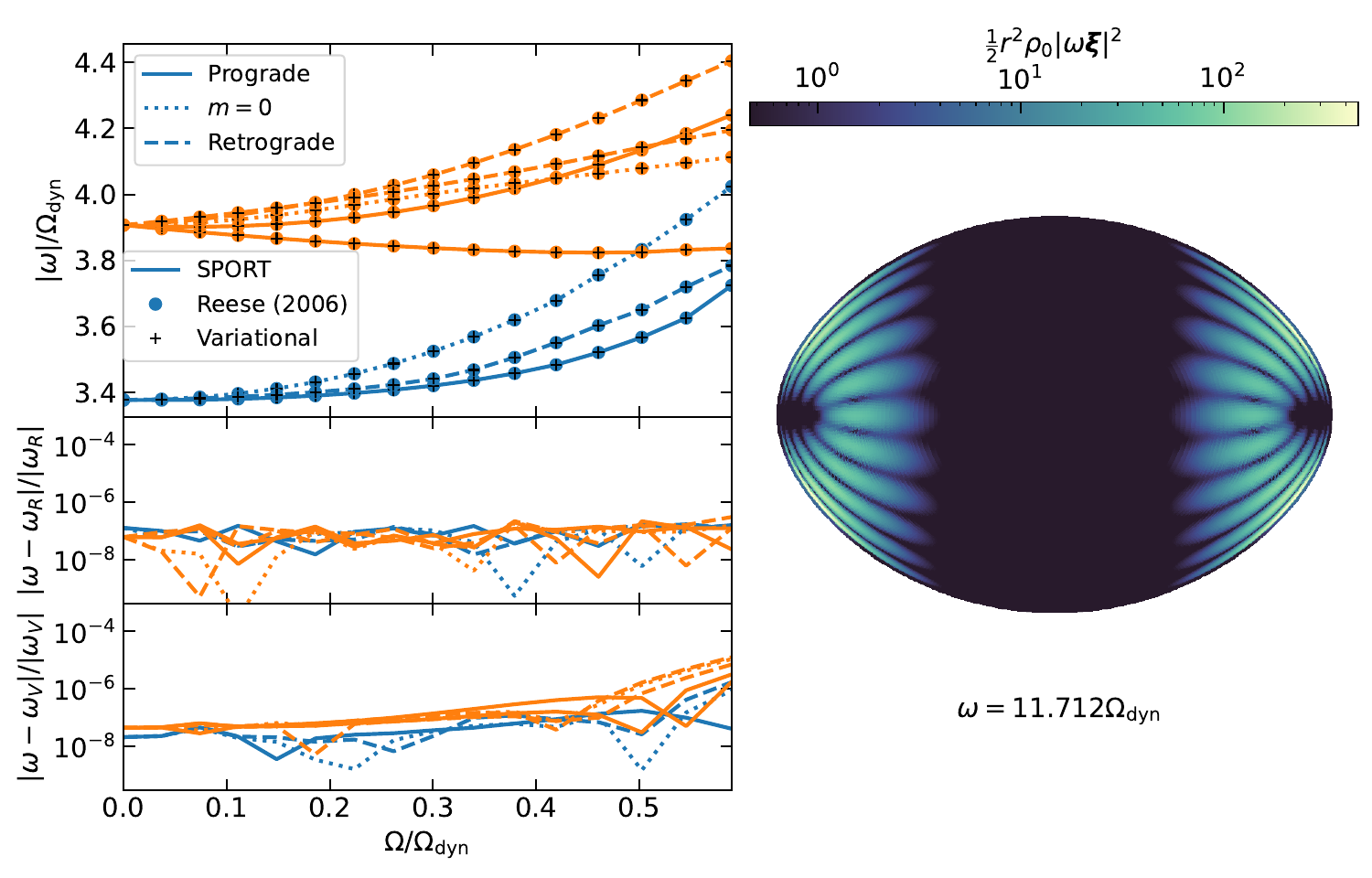}
    \caption{Left: comparison between \texttt{SPORT} (lines) calculations of lowest radial order dipole (blue) and quadrupole (orange) mode frequencies against values reported in \citet[][points]{ReeseThesis} and variational frequencies (plus signs), as a function of rotation rate. Right: cross-section demonstrating the kinetic energy distribution for an $m=2$ island mode at $\Omega/\Omega_{\rm dyn}=0.8$. \label{fig:n3qdip}}
\end{figure*}

As an additional example, Figure \ref{fig:n3qdip} demonstrates very close agreement with past calculations of the dipole and quadrupole, longest wavelength (radial order $1$ in the non-rotating limit) acoustic modes for $n=3,$ $\Gamma_1=5/3$ polytropes. The righthand cross-section in Figure \ref{fig:n3qdip} illustrates the kinetic energy density of an acoustic island mode \cite[e.g.,][]{Reese2009b}. The lefthand panels compare values and relative differences between frequencies computed with \texttt{SPORT}, reported by \citet{ReeseThesis} \citep[see also][]{Guo2026}, and computed from an integral expression related to the variational principle derived by \citet{LyndenBell1967}. Derived from the inner product $\int_V\rho_0\boldsymbol{\xi}^*\cdot$[Equation \eqref{eq:EoMcxi}]${\rm d}V$ \citep[e.g.,][]{Reese2006,Unno1989,AFDnotes}, this expression can be written for rigid rotators with vanishing surface pressure and density as
\begin{equation}\label{eq:var}
    \omega_V^2\int_V\rho_0|\boldsymbol{\xi}|^2{\rm d}V 
    +\omega_V\int_V2{\rm i}\rho_0
    \boldsymbol{\Omega}\cdot(\boldsymbol{\xi}\times\boldsymbol{\xi}^*)
    {\rm d}V
    +\int_V\left[ 
        \frac{1}{c_A^2}
        (\boldsymbol{\xi}^*\cdot\boldsymbol{\mathcal{G}})
        (\boldsymbol{\xi}\cdot\boldsymbol{\mathcal{A}})
        -\frac{|\delta P|^2}{\Gamma_1P_0}
    \right]{\rm d}V
    +\int_{V_\infty}\frac{|\nabla\delta\Phi|^2}{4\pi G}{\rm d}V=0,
\end{equation}
where $\delta P=-\Gamma_1P_0\nabla\cdot\boldsymbol{\xi}-\boldsymbol{\xi}\cdot\nabla P_0$ is the Eulerian pressure perturbation, and the final volume integral is computed over all space (rather than just the interior of the rotating body). The accuracy of an oscillation calculation can be estimated by comparing variational frequencies $\omega_V$ computed by integrating over mode eigenfunctions inserted into Equation \eqref{eq:var}, and the frequencies resulting from the actual mode calculation \citep{Reese2006,Reese2013,Reese2021}. The relative differences $\lesssim10^{-8}-10^{-6}$ shown in Figure \ref{fig:n3qdip} are representative for the calculations presented in this paper. 

\begin{figure*}
    \centering
    \includegraphics[width=\textwidth]{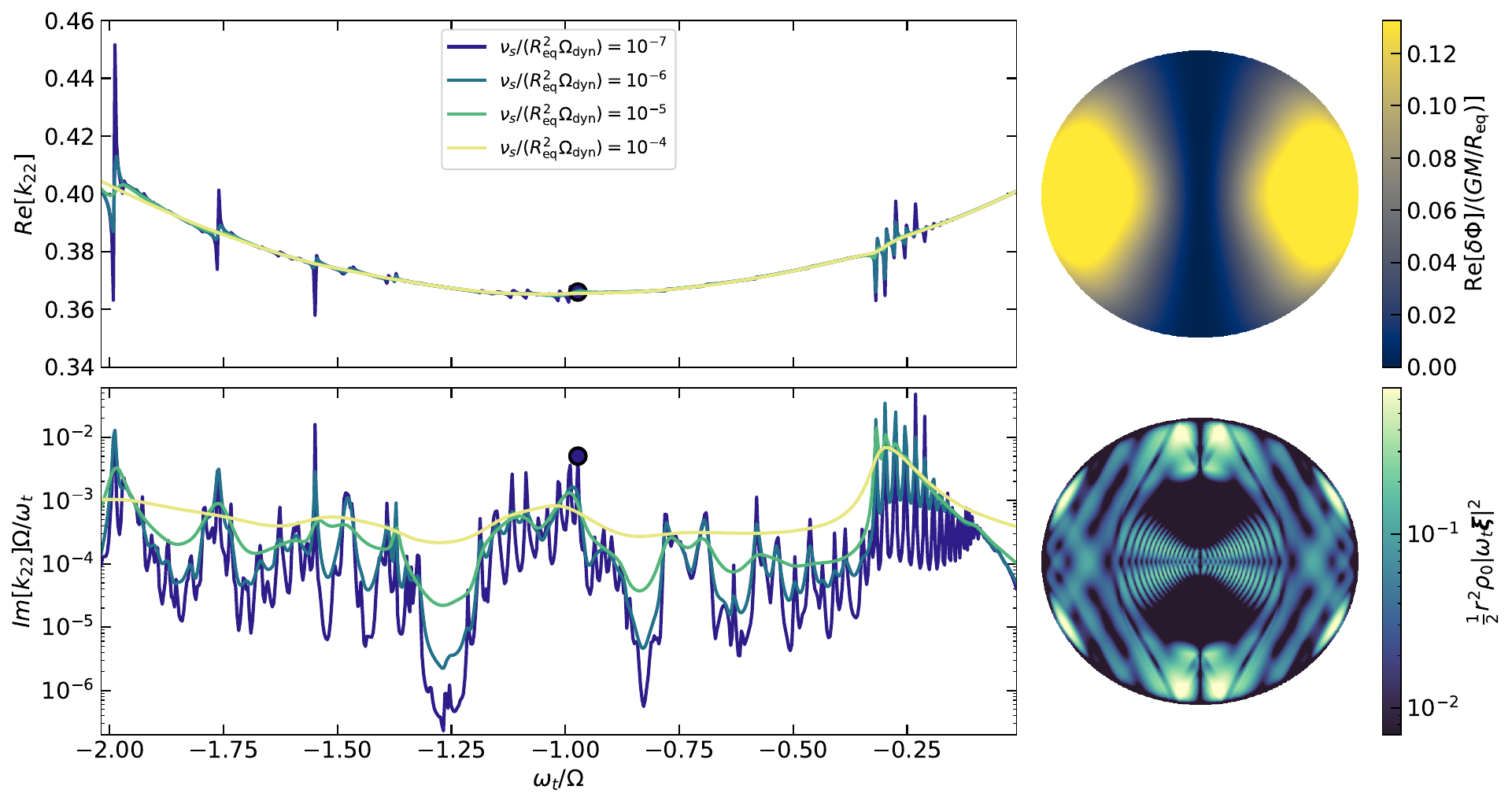}
    \caption{Similar to Figures \ref{fig:n15frict} and \ref{fig:n15visct}, but for tidal calculations using a realistic, fuzzy-core model of Saturn, and constant values of kinematic shear viscosity $\nu_s=\mu_s/\rho_0$. The lower righthand cross-section depicts the spatial distribution of kinetic energy associated with the ($\nu_s/(R_{\rm eq}^2\Omega_{\rm dyn})=10^{-7}$) tidal wave driven at $\omega_t\simeq-\Omega$. \label{fig:satide}}
\end{figure*}

\subsection{Heterogeneous internal structure}\label{sec:hetero}
Figure \ref{fig:satide} plots \texttt{SPORT} tidal calculations for a realistic interior model of Saturn build from ab initio equations of state. This interior model \citep[one of the better-fitting models from][]{Mankovich2023} includes both a stably stratified ``fuzzy core'' produced by a composition gradient, topped by a convective envelope modeled as an isentropic layer. The profiles of ${\rm Im}[k_{22}]$ computed with decreasing values of a constant kinematic shear viscosity $\nu_s=\mu_s/\rho_0$ exhibit a rich spectrum of resonances. The lower right cross-section shows the distribution of wave kinetic energy produced at the resonance indicated by the dark blue dot. The tide driven at this frequency involves the mixture of a gravito-inertial mode in the stratified core, with pure inertial waves in the convective envelope \citep[e.g.,][]{Ogilvie2004,Ogilvie2007,Ogilvie2009,Ogilvie2013,Goodman2009,Papaloizou2010,Lin2021,Lin2023,Dewberry2023,Astoul2023,Pontin2024,Dhouib2024}. The narrow shear layers produced by inertial wave scattering off of the fuzzy core require a much larger number of subdomains and spherical harmonics to resolve than comparable calculations in a fully isentropic or stably stratified model; the $\nu_s=10^{-7}R_{\rm eq}^2\Omega_{\rm dyn}$ calculations shown in Figure \ref{fig:satide} required $N_s=40$ and $\ell_{\rm max}=240$ to produce consistent evaluations of ${\rm Im}[k_{22}]$ from the gravitational potential and the dissipation integral.

\begin{figure*}
    \centering
    \includegraphics[width=\textwidth]{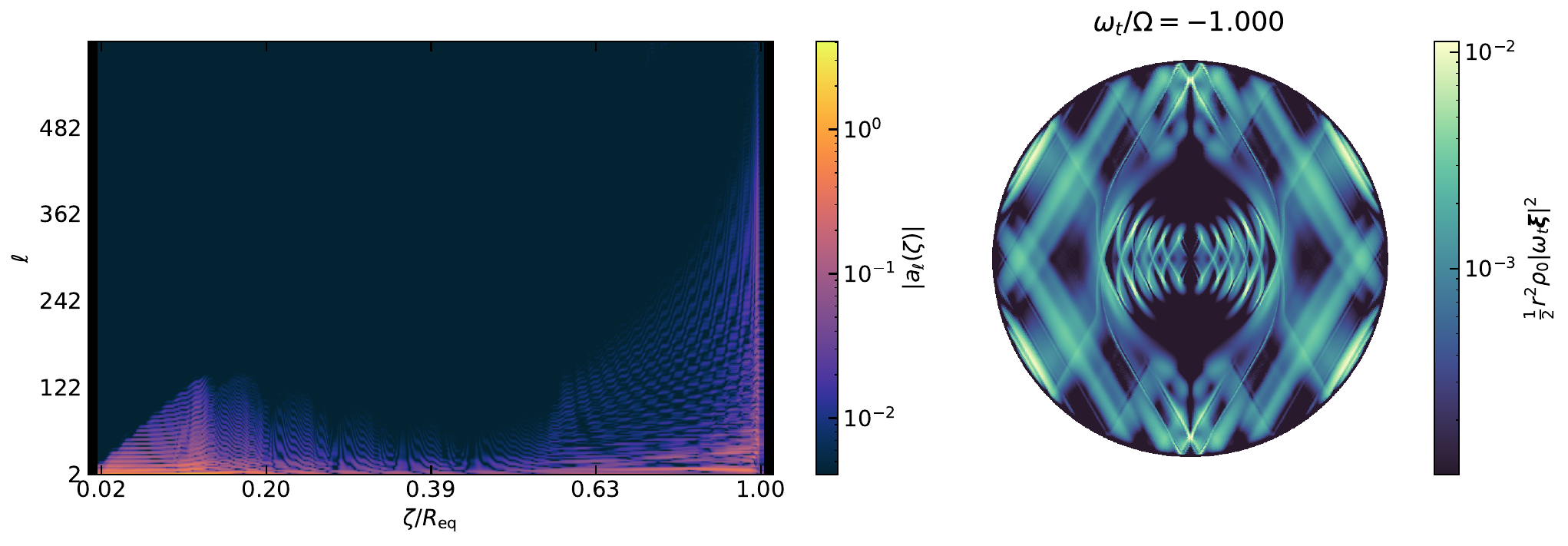}
    \caption{Spectral coefficient amplitudes $|a_\ell(\zeta)|$ (left) and kinetic energy density (right) for a tide computed for a spherically symmetric polytrope with a stratified core, and $\mu_s=10^{-10}M\Omega_{\rm dyn}/R_{\rm eq}$. Omitting centrifugal flattening (while retaining the the non-perturbative influence of the Coriolis force) enables a less expensive numerical calculation (in this case with $N_s=50,N_\zeta=16,\ell_{\rm max}=600$).\label{fig:satsph}}
\end{figure*}

Such resolutions are achievable on server-grade GPUs, or with \texttt{SPORT} installations running on a CPU-only version of \texttt{JAX}. Alternatively, \texttt{SPORT} also allows the specification of a rotation rate for spherically symmetric, unflattened calculations. The simplified, doubly block-tridiagonal nature of the projected and domain decomposed equations in spherical symmetry (see Appendices \ref{app:sph} and \ref{app:sphv}) enables calculations at a fraction of the runtime and memory overhead required for oblate models. Figure \ref{fig:satsph} shows the tide driven at the same frequency in a spherically symmetric, $n=1.5$ polytrope with $\Omega=0.4\Omega_{\rm dyn}$, a constant dynamic shear viscosity $\mu_s=10^{-10}M\Omega_{\rm dyn}/R_{\rm eq}$, and stable stratification introduced by the parameterization
\begin{equation}
    \Gamma_1=
    \begin{cases}
    5/3 + \left\{
        1 - \cos\left[2\pi (r/r_{\rm env} - 1)\right]
    \right\},
    & 0 \leq r \leq r_{\rm env}, \\
    5/3, & r_{\rm env}\leq r \leq R_{\rm eq},
\end{cases}
\end{equation}
for $r_{\rm env}=0.6R_{\rm eq}$. For viscosities this low, resolving the shear layers produced by inertial wave scattering requires the inclusion of harmonics with degrees up to $\ell_{\rm max}=600$.

\begin{figure*}
    \centering
    \includegraphics[width=\textwidth]{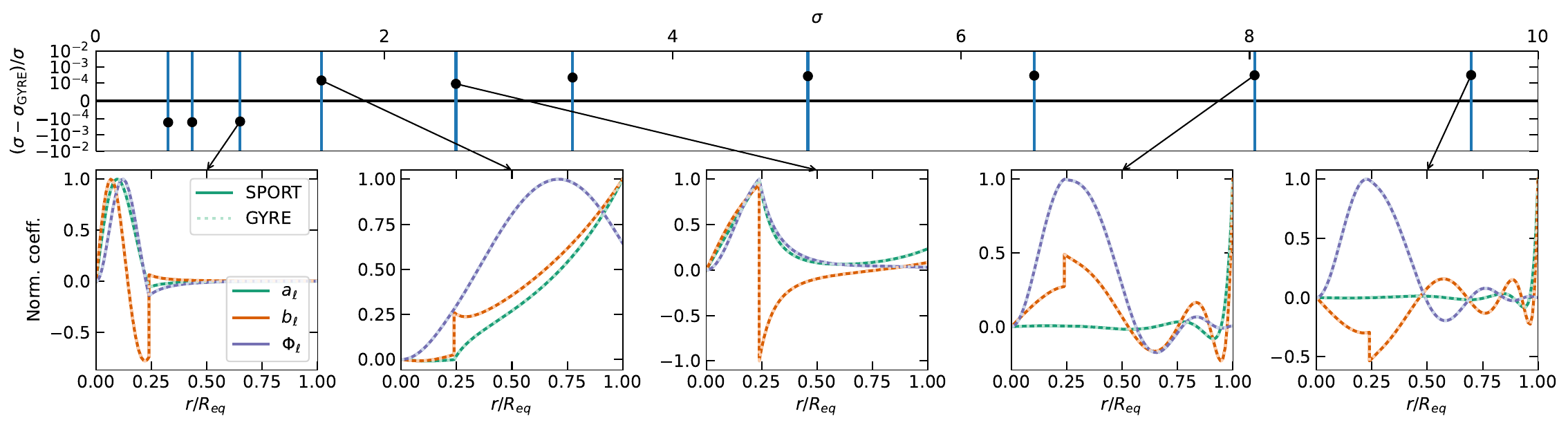}
    \caption{Top: relative difference between frequencies computed by \texttt{SPORT} and \texttt{GYRE} for the oscillations of a composite polytrope with a discontinuous density jump at $r\simeq0.25R_{\rm eq}$. Bottom: spectral coefficients $a_\ell$ (radial displacement), $b_\ell$ (horizontal displacement), and $\Phi_\ell$ (gravitational perturbation) computed both with \texttt{SPORT} (darker solid lines) and \texttt{GYRE} (lighter dashed lines).  From left to right, these panels depict an internal gravity (g-)mode, a fundamental (f-)mode, an interface mode, and two acoustic (p-)modes. \label{fig:cpoly}}
\end{figure*}

\subsection{Interior models with discontinuities}\label{sec:discty}
The domain decomposition, coordinate mapping, and interface matching adopted in \texttt{SPORT} naturally enables the accurate calculation of oscillation modes for rotating fluid bodies with internal discontinuities. Starting in the non-rotating limit, Figure \ref{fig:cpoly} compares oscillations computed for a composite polytrope with a discontinuous density jump at $r\simeq0.23R_{\rm eq}$ against results obtained with \texttt{GYRE} \citep{Townsend2013}. The discontinuity in this model involves a density contrast of $\rho_0^-/\rho_0^+=1.65$ across the interface, and it separates a stably stratified core with polytropic index $n=3$ from an isentropic outer envelope with $n=1.5$. The top panel of the figure demonstrates that the frequencies computed in \texttt{SPORT} for a sequence of gravity, fundamental, interface, and acoustic modes agree with those found in \texttt{GYRE} to roughly one part in $10^4-10^3$. For the calculations with \texttt{SPORT}, the (exhaustive) sequence of $\ell=m=2$ modes with frequencies between $\sigma/\Omega_{\rm dyn}=0.5$ and $10$ was identified using the adaptive search strategy involving the poles of AAA approximations described in Section \ref{sec:mode}.

\begin{figure*}
    \centering
    \includegraphics[width=\textwidth]{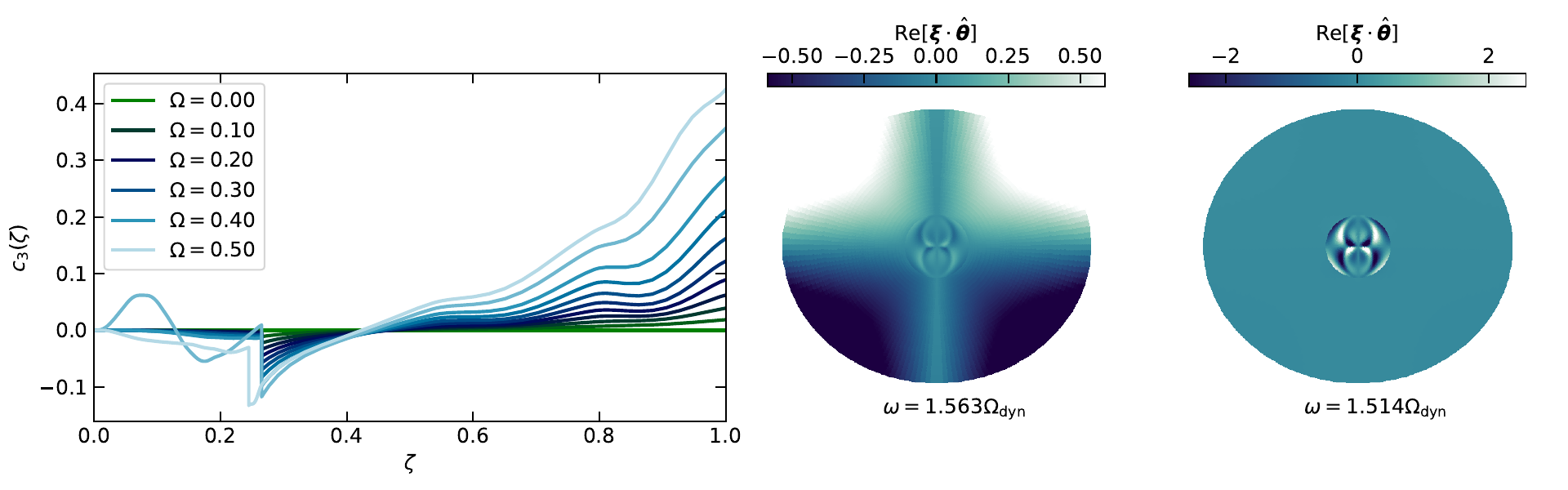}
    \caption{Left: toroidal coefficients $c_3(\zeta)$ for sectoral, $m=2$ fundamental oscillations computed for rotationally flattened versions of the composite polytrope used to compute the modes shown in Figure \ref{fig:cpoly}. Middle, right: $\theta$-component of the Lagrangian displacement for an f-mode (middle) and g-mode (right) undergoing avoided crossing at $\Omega=0.46\Omega_{\rm dyn}$. \label{fig:rcpoly}}
\end{figure*}

The bottom panels show similarly close agreement between eigenfunctions computed with the two codes. Figure \ref{fig:cpoly} also illustrates that although the interface conditions \eqref{eq:xzcty}-\eqref{eq:pgcty} ensure the continuity of the radial displacement $a_\ell$, gravitational perturbation $\Phi_\ell$, and Lagrangian pressure perturbation $\Delta P=-\Gamma_1P_0\nabla\cdot\boldsymbol{\xi}$, discontinuous interior models can introduce discontinuities in their derivatives, as well as in the horizontal displacement $b_\ell$. The left-hand panel in Figure \ref{fig:rcpoly} shows that similar discontinuities can manifest in the toroidal coefficients $c_\ell$, when discontinuous models are spun up. Each curve plots $c_3(\zeta)$ for $m=2$, sectoral ($\ell\sim m$) fundamental oscillations computed for the same composite polytrope used in Figure \ref{fig:cpoly}, but with increasingly rapid rotation. The interior models used for these calculations were flattened using the code \texttt{RUBIS} \citep{Houdayer2023}, before being transferred into \texttt{SPORT}. The righthand cross-sections in Figure \ref{fig:rcpoly} plot the $\theta$ component of the Lagrangian displacement for both the sectoral f-mode at $\Omega=0.46\Omega_{\rm dyn}$ (left), and an internal gravity mode that the f-mode mixes with at this rotation right (right).

\begin{figure*}
    \centering
    \includegraphics[width=\textwidth]{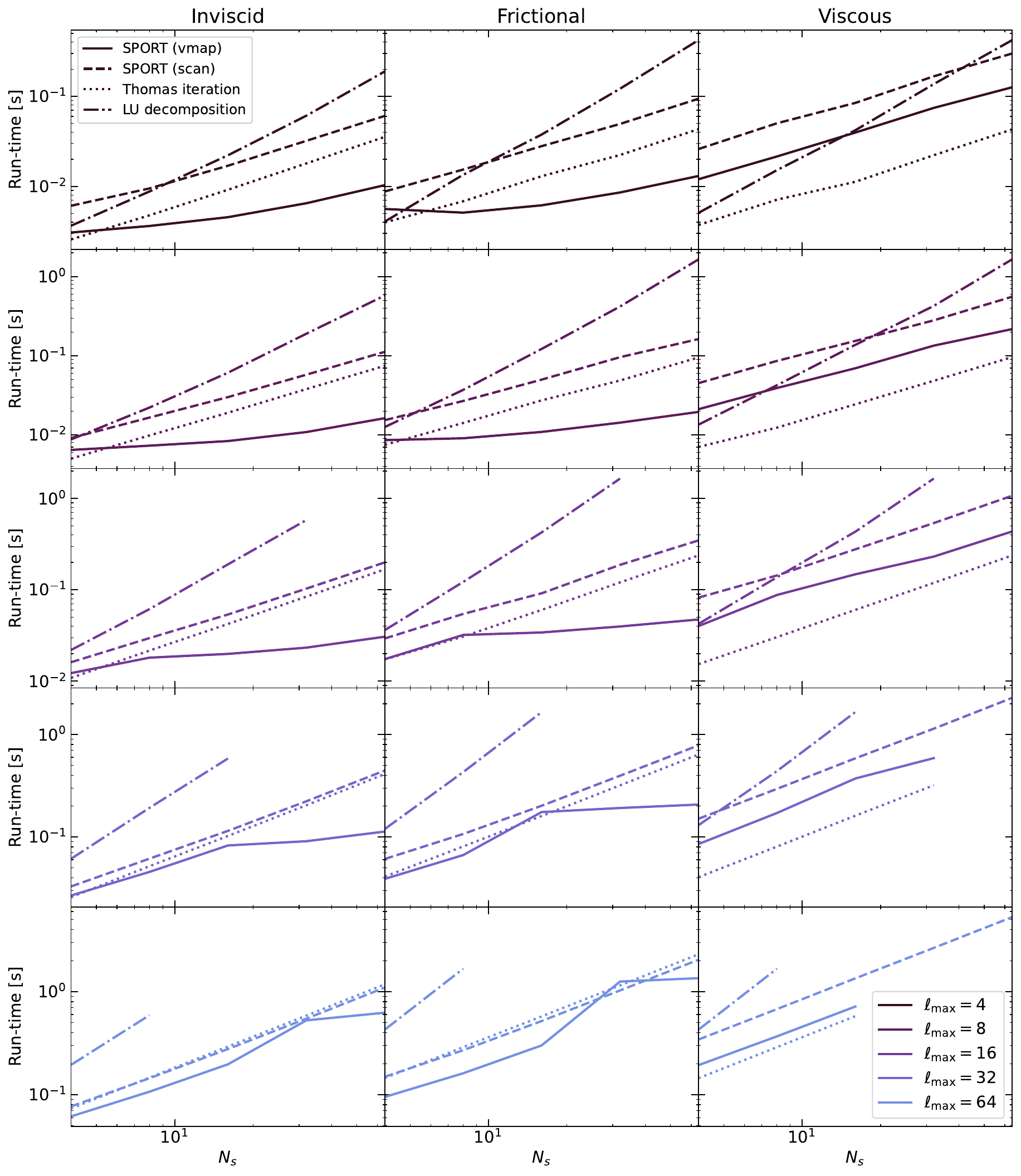}
    \caption{Run-time for a single representative ($m=2$) tidal wave calculation in \texttt{SPORT} (for an $n=1$ polytrope with $N_\zeta=16$), using two different approaches to mapping over model subdomains (solid and dashed lines), contrasted with alternative approaches to solving comparable linear systems involving the global system matrices (dotted and dot-dashed lines). Panel rows correspond to calculations done with different spherical harmonic degree truncations, and columns show calculations with/without frictional and viscous damping. All calculations were performed on an NVIDIA Tesla A100 GPU with 80GB of VRAM.\label{fig:scale}}
\end{figure*}

\subsection{Performance}\label{sec:perf}
Figure \ref{fig:scale} compares the performance of the methods for direct solution of the (tidally) driven wave boundary value problem implemented in \texttt{SPORT} (see Section \ref{sec:lwave}) against representative alternatives. The subplots show execution time against the number of subdomains ($N_s$), for calculations with $N_\zeta=16$, $m=2$, and different values of $\ell_{\rm max}$ in each panel. The solid and dashed lines correspond to \texttt{SPORT} calculations in which the \texttt{JAX} transformations \texttt{vmap} and \texttt{scan} are (respectively) applied to local calculations of boundary Green's functions across all subdomains (\texttt{vmap} is applied to the local calculations \emph{within} each subdomain in both cases). The three columns show calculations in the absence of damping (in which case system matrices are purely real), with a frictional damping, and with a viscous damping. Because a single iteration of this direct solve dominates the run-time of the Krylov subspace method described in Section \ref{sec:mode}, Fig. \ref{fig:scale} provides a representative view of the cost of normal mode calculations as well.

As a point of comparison, the dotted line shows calculations in which a \texttt{JAX} implementation of block-tridiagonal Thomas iteration (which is included in \texttt{SPORT} and used for the calculation of global solutions from local ones) is applied directly to a comparable linear system. Similarly, the dash-dotted and widely dotted curves plot the run-times for direct solves (via LU-decomposition) of a global system matrix. Because the current version of \texttt{SPORT} does not support these alternative approaches directly, the off-diagonal blocks in these comparison calculations---which would normally be used to apply interface conditions---have been replaced with random matrices.

The lower execution times of the \texttt{SPORT} calculations using \texttt{vmap} (which automatically parallelizes calculations) illustrate the primary advantage of the method described in Section \ref{sec:lwave}, which is that the step of computing local boundary Green's functions is inherently more parallelizable than approaches dealing instead with the global system matrices (through either a Thomas iteration or a full LU-decomposition). This advantage is reduced in calculations using a less memory intensive but intrinsically serial \texttt{scan} through subdomains, and with the additional local solutions required for the current implementation of viscous damping (see Appendix \ref{app:visc}). 

Nevertheless, Figure \ref{fig:scale} demonstrates millisecond to sub-second runtimes for calculations involving high resolution (and high order) in the quasiradial direction, and tens of spherical harmonic degrees, which covers a wide range of use cases in asteroseismology and the study of tidal interactions. The lower resolution calculations shown in Figure \ref{fig:scale} can be parallelized over multiple frequencies (\texttt{SPORT} provides functionality for such parallelization through an additional \texttt{vmap} transformation), or run on consumer-grade laptops and workstations. We also emphasize that Figure \ref{fig:scale} compares run-times exclusively for \emph{direct} linear solves. In the future we plan to explore the value of incorporating additional iterative methods and sparse solvers, a process made straightforward by modularity of the model flattening, domain decomposition, and spectral operations in \texttt{SPORT}.

\section{Summary and Outlook}\label{sec:conc}
We have developed a numerical method for computing the normal mode oscillations and tidally driven waves of rapidly rotating rotating stars and fluid planets. Our approach builds on previous pioneering work, and includes a new spheroidal coordinate mapping, a parallelizable direct method for computing both eigenmode and driven solutions, and a variety of treatments for wave dissipation in flattened objects. We have presented several example calculations of normal mode oscillations and tidally driven waves, computed for both polytropic and more realistic interior models. Along with this publication, we provide a GPU-accelerated and automatically differentiable implementation of this method built on \texttt{JAX}, which we hope will be useful to the asteroseismic, exoplanet, and planetary science communities. Future improvements to \texttt{SPORT} could include the addition of alternative solve strategies, and support for multi-GPU parallelization. Additionally, \texttt{SPORT} could be extended to include additional physics, such as Lorentz forces from magnetic fields, thermal diffusion, or elastic restoring forces in solid media.

\begin{acknowledgments}
JWD acknowledges helpful conversations with Rich Townsend and Daniel Lecoanet, as well as the use of large language models (Claude Opus 4.6-5.5) to aggregate and summarize information related to the \texttt{JAX} API, AAA functional approximation, numerical linear algebra methods, and the merits of different tensor coordinate representations. Prior to the submission of our manuscript, generative AI was not used to write the code in \texttt{SPORT}, or the text in this paper. Responsibility for the final manuscript lies entirely with the authors.
\end{acknowledgments}

\begin{contribution}
JWD developed \texttt{SPORT}, and wrote the first draft of the paper. 
All other authors contributed to testing, validation, and paper revision.


\end{contribution}

%
\facilities{
    The computational resources for this work were provided in part by the University of Massachusetts Amherst’s partnership with the Unity Research Computing Platform, a multi-institutional cluster led by the University of Massachusetts and the University of Rhode Island.
}

\software{
    \texttt{JAX} \citep{JAX},
    \texttt{numpy} \citep{numpy},
    \texttt{matplotlib} \citep{matplotlib},
    \texttt{scipy} \citep{scipy},
    \texttt{CMasher} \citep{CMasher}
}


\appendix

\section{Projection}\label{app:proj}
Our approach to projecting the linearized equations onto spherical harmonics largely follows that of many previous authors \citep[e.g.,][]{Ogilvie2004,Reese2006,Reese2009b,Reese2013,Reese2021,Ouazzani2012}. To identify the specific form of the equations solved in \texttt{SPORT}, and to highlight analytical simplifications that have been made to reduce numerical error, we describe these projections in this and the following appendices. 

Expressed on the contravariant basis ${\bf E}^i$ of a general curvilinear coordinate system $(\zeta,\theta,\phi)$, Equations \eqref{eq:lpoi}-\eqref{eq:EoMcxi} can be written as
\begin{align*}
    \omega^2g_{ij}\xi^j
    +2\text{i}\omega J\epsilon_{ijk}\Omega^j\xi^k
    -R_i\partial_k(\Omega^2)\xi^k
    +\partial_i(\mathcal{G}_l\xi^l+c_A^2\mathcal{D})
    -\mathcal{A}_i\mathcal{D}
    -\partial_i\delta\Phi
    &=-f_i,
\\
    J\mathcal{D} - \partial_k(J\xi^k)
    &=0,
\\
    4\pi G\partial_k(\rho_0J\xi^k)
    -\partial_j(Jg^{jk}\partial_k\delta\Phi)
    &=0,
\end{align*}
where upper and lower indices indicate contravarance and covariance, their pairing indicates summation, $R_i$ are covariant components of the vector ${\bf R}=R\hat{\bf R}$, $\epsilon_{ijk}$ is the Levi-Civita symbol, $g_{ij}={\bf E}_i\cdot{\bf E}_j$ is the metric tensor, and $J$ the coordinate Jacobian. For the coordinate system described in Section \ref{sec:coords}, the metric tensor and its inverse are given by \citep{Rieutord2016}
\begin{align}
    g_{ij}
    =\left[
        \begin{matrix}
            r_\zeta^2 & r_\zeta r_{\theta} & 0 \\
            r_\zeta r_{\theta} & r^2+r_{\theta}^2 & 0 \\
            0 & 0 & r^2s^2
        \end{matrix}
    \right],
    \hspace{2em}
    g^{ij}
    =\left[
        \begin{matrix}
            \dfrac{1}{r_\zeta^2}\left(1 + \dfrac{r_\theta^2}{r^2}\right) &
            \dfrac{-r_{\theta}}{r^2r_\zeta} &
            0 \\
            \dfrac{-r_{\theta}}{r^2r_\zeta} &
            \dfrac{1}{r^2} &
            0 \\
            0 & 0 & \dfrac{1}{r^2s^2}
        \end{matrix}
    \right],
\end{align}
while the Jacobian is
\begin{equation}
    J=\sqrt{\text{det}g_{ij}}
    =r_\zeta r^2s,
\end{equation}
where $r_i$ denotes the partial derivative $\partial_i r$ of $r(\zeta,\theta)$ by the coordinate indexed by $i$, and we have written $s=\sin\theta,c=\cos\theta$. For vanishing ${\bf f}=0$, the linearized equations can then be written in components as
\begin{align}\label{eq:lc1}
    \omega^2(r_\zeta^2\xi^\zeta + r_\zeta r_\theta \xi^\theta)
    -r_\zeta rs^2[
        2\text{i}\omega \Omega\xi^\phi 
        +\partial_k(\Omega^2)\xi^k
    ]
    +\partial_\zeta(\mathcal{G}_l\xi^l+c_A^2\mathcal{D})
    -\mathcal{A}_\zeta\mathcal{D}
    -\partial_\zeta\delta\Phi
    &=0,
\\\label{eq:lc2}
    \omega^2[
        r_\zeta r_\theta\xi^\zeta 
        + (r^2 + r_\theta^2)\xi^\theta
    ]
    -rs\left(cr  + sr_\theta\right)
    [
        2\text{i}\omega \Omega\xi^\phi
        +\partial_k(\Omega^2)\xi^k
    ]
    +\partial_\theta(\mathcal{G}_l\xi^l+c_A^2\mathcal{D})
    -\mathcal{A}_\theta\mathcal{D}
    -\partial_\theta\delta\Phi
    &=0,
\\\label{eq:lc3}
    \omega^2r^2s^2\xi^\phi
    +2\text{i}\omega s\Omega
    \left[
        r sr_\zeta\xi^\zeta
        +r\left(
            cr
            +sr_\theta
        \right)\xi^\theta
    \right]
    +\partial_\phi(\mathcal{G}_l\xi^l)
    +c_A^2\partial_\phi\mathcal{D}
    -\partial_\phi\delta\Phi
    &=0,
\\\label{eq:lc4}
    \mathcal{D}
    -\left(
        \partial_\zeta 
        +2\frac{r_\zeta}{r}
        +\frac{r_{\zeta\zeta}}{r_\zeta}
    \right)\xi^\zeta
    -\left(
        \partial_\theta 
        +\frac{c}{s}
        +2\frac{r_\theta}{r} 
        +\frac{r_{\zeta\theta}}{r_\zeta}
    \right)\xi^\theta
    -\partial_\phi \xi^\phi
    &=0,
\\\label{eq:lc5}
    \left(
        \frac{(r^2+r_\theta^2)}{r_\zeta^2}\partial^2_{\zeta\zeta}
        +r^2\mathcal{P}_\zeta\partial_\zeta
        -\frac{2r_\theta}{r_\zeta}\partial^2_{\theta\zeta}
        +\frac{c}{s}\partial_\theta
        +\frac{1}{s^2}\partial^2_{\phi\phi}
    \right)\delta\Phi
    +4\pi r^2(
        \xi^k\partial_k\rho_0
        +\rho_0\mathcal{D}
    )
    &=0,
\end{align}
where
\begin{equation}
    P_\zeta=
    \frac{1}{r^2r_\zeta^3}
    \left[ 
        2rr_\zeta^2
        +2r_\theta r_\zeta r_{\zeta\theta}
        -(r^2+r_\theta^2)r_{\zeta\zeta}
        -r_\zeta^2r_{\theta\theta}
        - \frac{c}{s}r_\theta r_\zeta^2
    \right].
\end{equation}

Inserting the expansions of Equations \eqref{eq:exp1}-\eqref{eq:exp5} into Equation \eqref{eq:lc1} and taking the inner product
$\langle Y_{\ell m},[$Eq. \eqref{eq:lc1}$]\rangle=\int_0^{2\pi}\int_0^\pi Y_{\ell m}^*[$Eq. \eqref{eq:lc1}$]\sin\theta{\rm d}\theta {\rm d}\phi$
with a spherical harmonic $Y_{\ell m}$ of arbitrary degree $\ell$ produces
\begin{align}\label{eq:pr1}
    &\langle\omega^2r_\zeta\rangle_{YY}^{\ell n} a_n 
    +\left\langle\omega^2\frac{r_\theta}{r}\right\rangle_{YT}^{\ell n} b_n 
    -\left\langle\omega^2\frac{r_\theta}{r}\right\rangle_{YP}^{\ell n}c_n
    -\langle 2\omega \Omega s\rangle_{YP}^{\ell n}b_n
    +\langle 2\omega \Omega s\rangle_{YT}^{\ell n}c_n
    \\&\hspace{2em}\notag
    +\partial_\zeta(\langle \mathcal{G}_r\rangle_{YY}^{\ell n} a_n)
        -\langle rs^2\partial_\zeta(\Omega^2)\rangle_{YY}^{\ell n} a_n
    +\partial_\zeta\left(
        \left\langle \frac{\mathcal{G}_\theta}{rr_\zeta}\right\rangle_{YT}^{\ell n} b_n
    \right)
    -\langle s^2\partial_\theta(\Omega^2)\rangle_{YT}^{\ell n} b_n
    \\&\hspace{2em}\notag
    -\partial_\zeta\left(\left\langle \frac{\mathcal{G}_\theta}{rr_\zeta}\right\rangle_{YP}^{\ell n}c_n\right)
    +\langle s^2\partial_\theta(\Omega^2)\rangle_{YP}^{\ell n}c_n
    +\partial_\zeta(\langle c_A^2\rangle_{YY}^{\ell n} \mathcal{D}_n)
    -\langle \mathcal{A}_\zeta\rangle_{YY}^{\ell n} \mathcal{D}_n
    -\partial_\zeta\Phi_\ell
    =0,
\end{align}
where $\mathcal{G}_r=\mathcal{G}_\zeta/r_\zeta$ is the radial (rather than $\zeta$) component of the effective gravity, we have introduced the shorthand
\begin{align}
    \langle f\rangle_{YY}^{\ell n}&=\langle Y_{\ell m},f Y_{n m}\rangle,
\\
    \langle f\rangle_{YT}^{\ell n}&=\langle Y_{\ell m},f \partial_\theta Y_{n m}\rangle,
\\
    \langle f\rangle_{YP}^{\ell n}&=\langle Y_{\ell m},f \text{i}D_\phi Y_{n m}\rangle,
\\
    \langle f\rangle_{TY}^{\ell n}&=\langle \partial_\theta Y_{\ell m},f Y_{n m}\rangle,
\\
    \langle f\rangle_{TT}^{\ell n}&=\langle \partial_\theta Y_{\ell m},f \partial_\theta Y_{n m}\rangle,
\\
    \langle f\rangle_{TP}^{\ell n}&=\langle \partial_\theta Y_{\ell m},f \text{i}D_\phi Y_{n m}\rangle,
\\
    \langle f\rangle_{PY}^{\ell n}&={\rm i}\langle D_\phi Y_{\ell m},f Y_{n m}\rangle,
\\
    \langle f\rangle_{PT}^{\ell n}&={\rm i}\langle D_\phi Y_{\ell m},f \partial_\theta Y_{n m}\rangle,
\\
    \langle f\rangle_{PP}^{\ell n}&=\langle D_\phi Y_{\ell m},f D_\phi Y_{n m}\rangle,
\\
    \langle f\rangle_L^{\ell n}&=\langle f\rangle_{TT}^{\ell n}+\langle f\rangle _{PP}^{\ell n}
\\
    \langle f\rangle_X^{\ell n}&=\langle f\rangle_{PT}^{\ell n}-\langle f\rangle _{TP}^{\ell n},
\end{align}
to denote integrals over arbitrary functions $f(\zeta,\theta)$, and paired indices $n$ indicate summation over the truncated spherical harmonic bases. Meanwhile,
$\langle\partial_\theta Y_{\ell m},[$Eq. \eqref{eq:lc2}$]\rangle
-{\rm i}\langle D_\phi Y_{\ell m},({\rm i}/s)[$Eq. \eqref{eq:lc3}$]\rangle$ produces
\begin{align}\label{eq:pr2}
    &\langle \omega^2r_\theta\rangle_{TY}^{\ell n}a_n
    +\left(
        \left\langle  \frac{\omega^2r}{r_\zeta}\right\rangle_L^{\ell n}
        +\left\langle \frac{\omega^2 r_\theta^2}{r r_\zeta}\right\rangle_{TT}^{\ell n}
    \right)b_n
    +\left(
        \left\langle\frac{\omega^2r}{r_\zeta}\right\rangle_X^{\ell n}
        -\left\langle \frac{\omega^2r_\theta^2}{rr_\zeta}\right\rangle_{TP}^{\ell n}
    \right)c_n
    \\&\hspace{1em}\notag
    +\langle 2\omega \Omega r s \rangle_{PY}^{\ell n}a_n
    +\langle 2\omega \Omega \Theta\rangle_X^{\ell n}b_n 
    +\langle 2\omega \Omega \Theta \rangle_L^{\ell n}c_n
    \\&\hspace{2em}\notag
    +\left[ 
        \langle \ell(\ell + 1)\mathcal{G}_r\rangle_{YY}^{\ell n}
        -\langle rs\Theta\partial_\zeta(\Omega^2)\rangle_{TY}^{\ell n}
    \right]a_n
    +\left[
        \left\langle \ell(\ell+1)\frac{\mathcal{G}_\theta}{rr_\zeta}\right\rangle_{YT}^{\ell n}
        -\langle s\Theta\partial_\theta(\Omega^2)\rangle_{TT}^{\ell n}
    \right]b_n
    \\&\hspace{2em}\notag
    -\left[
        \left\langle \ell(\ell+1)\frac{\mathcal{G}_\theta}{rr_\zeta}\right\rangle_{YP}^{\ell n}
        -\langle s\Theta\partial_\theta(\Omega^2)\rangle_{TP}^{\ell n}
    \right]c_n
    +\left[ 
        \langle \ell(\ell+1)c_A^2\rangle_{YY}^{\ell n}
        -\langle \mathcal{A}_\theta \rangle_{TY}^{\ell n}
    \right]\mathcal{D}_n
    -\ell(\ell+1)\Phi_\ell
    =0,
\end{align}
where $\Theta=\left(cr+sr_\theta\right)/r_\zeta.$ Here we have made use of the identity
\begin{align}\label{eq:hid}
    \langle \partial_\theta Y_{\ell m},\partial_\theta f\rangle
    +\langle D_\phi Y_{\ell m},D_\phi f\rangle
    &=\langle\ell(\ell+1)Y_{\ell m} ,f\rangle,
\end{align}
for arbitrary functions $f=\tilde{f}(\zeta,\theta)\exp[{\rm i}m\phi]$. This identity, which removes the need for numerical $\theta$ derivatives of the effective gravity (which would themselves involve second derivatives of the background pressure), can be shown using a combination of integration by parts and spherical harmonic identities. 

Taking the combination
$\langle\partial_\theta Y_{\ell m},[$Eq. \eqref{eq:lc2}$]\rangle
-{\rm i}\langle D_\phi Y_{\ell m},({\rm i}/s)[$Eq. \eqref{eq:lc3}$]\rangle$ and making use of the related identity
\begin{align}\label{eq:tid}
     \langle D_\phi Y_{\ell m},\partial_\theta f\rangle
    -\langle \partial_\theta Y_{\ell m},D_\phi f\rangle
    &=0,
\end{align}
gives
\begin{align}\label{eq:pr3}
    &\langle \omega^2r_\theta\rangle_{PY}^{\ell n}a_n
    +\left(
        \left\langle \frac{\omega^2r}{r_\zeta}\right\rangle_X^{\ell n} 
        +\left\langle \frac{\omega^2 r_\theta^2}{r r_\zeta}\right\rangle_{PT}^{\ell n}
    \right)b_n
    +\left(
        \left\langle\frac{\omega^2r}{r_\zeta}\right\rangle_L^{\ell n}
        +\left\langle \frac{\omega^2r_\theta^2}{rr_\zeta}\right\rangle_{PP}^{\ell n}
    \right)c_n
    \\&\hspace{1em}\notag
    +\langle 2\omega \Omega r s \rangle_{TY}^{\ell n}a_n
    +\langle 2\omega \Omega \Theta \rangle_L^{\ell n}b_n 
    +\langle 2\omega \Omega \Theta\rangle_X^{\ell n}c_n
    \\&\hspace{2em}\notag
    -\langle rs\Theta\partial_\zeta(\Omega^2)\rangle_{PY}^{\ell n}a_n
    -\langle s\Theta\partial_\theta(\Omega^2)\rangle_{PT}^{\ell n}b_n 
    -\langle s\Theta\partial_\theta(\Omega^2)\rangle_{PP}^{\ell n}c_n
    -\langle \mathcal{A}_\theta \rangle_{PY}^{\ell n}\mathcal{D}_n
    =0.
\end{align}
Lastly, projecting the continuity and Poisson equations in the same way as Equation \eqref{eq:lc1} produces
\begin{align}
    &\partial_\zeta a_\ell
    +\langle 2r_\zeta/r\rangle_{YY}^{\ell n}a_n
    -\left(
        \left\langle \frac{n(n+1)}{r}\right\rangle_{YY}^{\ell n}
        -\left\langle \frac{r_\theta}{r^2}\right\rangle_{YT}^{\ell n}
    \right)b_n
    -\left\langle \frac{r_\theta}{r^2}\right\rangle_{YP}^{\ell n}c_n
    -\langle r_\zeta\rangle_{YY}^{\ell n}\mathcal{D}_n
    =0,
\\
    &\langle 4\pi r^2\partial_r\rho_0\rangle_{YY}^{\ell n}a_n
    +4\pi\left[ 
        \left\langle n(n+1)\frac{\rho_0r}{r_\zeta}\right\rangle_{YY}^{\ell n}
        -\left\langle \rho_0\partial_\theta\left(\frac{r}{r_\zeta}\right)\right\rangle_{YT}^{\ell n}
        -\left\langle \frac{\rho_0r}{r_\zeta}\right\rangle_L^{\ell n}
    \right] b_n&
    \\\notag&\hspace{1em}
    +4\pi\left[
         \left\langle \rho_0\partial_\theta\left(\frac{r}{r_\zeta}\right)\right\rangle_{YP}^{\ell n}
        -\left\langle \frac{\rho_0r}{r_\zeta}\right\rangle_X^{\ell n}
    \right]c_n
    +\langle 4\pi r^2\rho_0\rangle_{YY}^{\ell n}\mathcal{D}_n
    \\\notag&\hspace{2em}
    +\left[
        \left\langle \frac{(r^2+r_\theta^2)}{r_\zeta^2}\right\rangle_{YY}^{\ell n}
        \partial^2_{\zeta\zeta}
        +\left(
            \langle r^2\mathcal{P}_\zeta\rangle_{YY}^{\ell n}
            -\left\langle \frac{2r_\theta}{r_\zeta}\right\rangle_{YT}^{\ell n}
        \right)
        \partial_\zeta
        -n(n+1)\delta_n^\ell
    \right]\Phi_n=0,
\end{align}
where we have used integration by parts to replace the term $\langle Y_{\ell m},r^2\partial_\theta\rho_0\xi^\theta\rangle$ with alternatives involving only the $\theta$ derivatives of the coordinate mapping (and not the density distribution $\rho_0$).

\subsection{Spherical limit}\label{app:sph}
As a check, we note that in the absence of centrifugal flattening, the projected equations simplify to
\begin{align}
    \omega^2a_\ell
    +\partial_\zeta(\mathcal{G}_ra_\ell)
    +\partial_\zeta(c_A^2\mathcal{D}_\ell)
    -\mathcal{A}_r \mathcal{D}_\ell
    -\partial_\zeta\Phi_\ell
    -\langle 2\omega \Omega s\rangle_{YP}^{\ell n}b_n
    +\langle 2\omega \Omega s\rangle_{YT}^{\ell n}c_n&
    \\\notag
    -\langle rs^2\partial_r(\Omega^2)\rangle_{YY}^{\ell n} a_n
    -\langle s^2\partial_\theta(\Omega^2)\rangle_{YT}^{\ell n} b_n
    +\langle s^2\partial_\theta(\Omega^2)\rangle_{YP}^{\ell n}c_n
    &=0,
\\
    \ell(\ell+1)\left(
        \omega^2 rb_\ell
        +\mathcal{G}_ra_\ell 
        +c_A^2\mathcal{D}_\ell
        -\Phi_\ell
    \right)
    +\langle 2\omega \Omega r s \rangle_{PY}^{\ell n}a_n
    +\langle 2\omega \Omega rc \rangle_X^{\ell n}b_n 
    +\langle 2\omega \Omega rc \rangle_L^{\ell n}c_n
    &
    \\\notag
    -\langle r^2sc\partial_r(\Omega^2)\rangle_{TY}^{\ell n}a_n
    -\langle rc s\partial_\theta(\Omega^2)\rangle_{TT}^{\ell n}b_n
    +\langle rc s\partial_\theta(\Omega^2)\rangle_{TP}^{\ell n}c_n
    &=0,
\\
    \ell(\ell+1)\omega^2rc_\ell
    +\langle 2\omega \Omega r s \rangle_{TY}^{\ell n}a_n
    +\langle 2\omega \Omega rc \rangle_L^{\ell n}b_n 
    +\langle 2\omega \Omega rc \rangle_X^{\ell n}c_n
    &
    \\\notag
    -\langle r^2c s\partial_r(\Omega^2)\rangle_{PY}^{\ell n}a_n
    -\langle rc s\partial_\theta(\Omega^2)\rangle_{PT}^{\ell n}b_n 
    -\langle rc s\partial_\theta(\Omega^2)\rangle_{PP}^{\ell n}c_n
    &=0,
\\
    \left(\partial_r + \frac{2}{r}\right)a_\ell
    -\ell(\ell+1)\frac{b_\ell}{r}
    -\mathcal{D}_\ell
    &=0,
\\
    4\pi r^2(\partial_r\rho_0a_\ell + \rho_0\mathcal{D}_\ell)
    +\left[
        r^2\partial^2_{rr}
        +2r\partial_r
        -\ell(\ell+1)
    \right]\Phi_\ell
    &=0,
\end{align}
where derivatives of $\Omega$ can be retained to allow for the study of differential rotation in the absence of flattening. In the spherical, rigidly rotating limit, the equation of motion simplifies further to
\begin{align}
    \omega^2a_\ell
    +2\omega\Omega[
        mb_\ell
        +(\ell-1)q_\ell c_{\ell-1}
        -(\ell+2)q_{\ell+1}c_{\ell+1}
    ]
    +\partial_\zeta(\mathcal{G}_ra_\ell)
    +\partial_\zeta(c_A^2\mathcal{D}_\ell)
    -\mathcal{A}_r \mathcal{D}_\ell
    -\partial_\zeta\Phi_\ell
    &=0,
\\
    (
        \omega^2 rb_\ell
        +\mathcal{G}_ra_\ell 
        +c_A^2\mathcal{D}_\ell
        -\Phi_\ell
    )\ell(\ell+1)
    +2\omega \Omega r[
        ma_\ell
        +mb_\ell
        +(\ell-1)(\ell+1)q_\ell c_{\ell-1}
        +\ell(\ell+2)q_{\ell+1}c_{\ell+1}
    ]
    &=0,
\\
    \omega^2rc_\ell \ell(\ell+1)
    +2\omega r\Omega[
        \ell q_{\ell+1}a_{\ell+1} - (\ell+1)q_\ell a_{\ell-1}
        +(\ell-1)(\ell+1)q_\ell b_{\ell-1}
        +\ell(\ell+2)q_{\ell+1}b_{\ell+1}
        +mc_\ell
    ]
    &=0,
\end{align}
where
\begin{equation}
    q_\ell=\left(\frac{\ell^2-m^2}{4\ell^2-1}\right)^{1/2},
\end{equation}
and $\tilde{q}_\ell=q_\ell/\ell$. These expressions agree with the inviscid terms in Equations 153-154 from \cite{Ogilvie2004}, after accounting for additional factors of $r$, $\omega$, and ${\rm i}$ in the definitions of $b_n,c_n$, as well as in the (contravariant) vector basis used to express the equation of motion. Finally, in the complete absence of rotation the linearized equation of motion collapses to
\begin{align}
    \omega^2a_\ell
    +\partial_r(\mathcal{G}_ra_n)
    +\partial_r(c_A^2\mathcal{D}_\ell)
    -\mathcal{A}_r \mathcal{D}_\ell
    -\partial_r\Phi_\ell
    &=0,
\\
    \omega^2 rb_\ell
    +\mathcal{G}_ra_\ell 
    +c_A^2\mathcal{D}_\ell
    -\Phi_\ell
    &=0,
\end{align}
with the equation governing toroidal coefficients $c_\ell$ completely decoupled.

\section{Tidal force projection}\label{app:ftide}
A tidal potential of the form $U=Ar^{n} Y_{n m}\exp[-{\rm i}\sigma_tt]$, where $n\geq|m|$, applies a specific force determined by the derivatives
\begin{align}
    \partial_\zeta U
    &=An r^{n-1}r_\zeta Y_{nm},
\\
    \partial_\theta U
    &=A\left(
        n r^{n-1} r_\theta Y_{nm}
        +r^n\partial_\theta Y_{nm}
    \right),
\\
    \partial_\phi U
    &=Ar^n \partial_\phi Y_{nm}.
\end{align}
For a tidal amplitude set (WLOG in linear theory) to $A=1$, the force terms appearing in the projected equation of motion components are then
\begin{align}
    \langle Y_{\ell m},f_{{\rm tide},\zeta}\rangle
    &=\langle n r_\zeta r^{n-1}\rangle_{YY}^{\ell n},
\\
    \langle \partial_\theta Y_{\ell m},f_{{\rm tide},\theta}\rangle
    -{\rm i}\langle D_\phi Y_{\ell m},\frac{{\rm i}}{s}f_{{\rm tide},\phi}\rangle
    &=\langle n r_\theta r^{n -1}\rangle_{TY}^{\ell n}
    +\langle r^{n}\rangle_L^{\ell n},
\\
    {\rm i}\langle D_\phi Y_{\ell m},f_{{\rm tide},\theta}\rangle
    -\langle \partial_\theta Y_{\ell m},\frac{{\rm i}}{s}f_{{\rm tide},\phi}\rangle
    &=0
\end{align}
for each $\ell$.

\section{Frictional damping}\label{app:fric}
The frictional damping force 
${\bf f}_{\rm fric}
=-\gamma\delta {\bf v}
=\gamma[
    {\rm i}\omega\boldsymbol{\xi}
    +rs(\boldsymbol{\xi}\cdot\nabla\Omega)\hat{\boldsymbol{\phi}}
]$ produces the additional projected terms
\begin{align}
    \langle Y_{\ell m},f_{{\rm fric},\zeta}\rangle
    &={\rm i}\gamma\left(
        \langle \omega r_\zeta\rangle_{YY}^{\ell n}a_n
        +\left\langle \frac{\omega r_\theta}{r}\right\rangle_{YT}^{\ell n} b_n
        -\left\langle \frac{\omega r_\theta}{r}\right\rangle_{YP}^{\ell n} c_n
    \right),
\\
    \langle \partial_\theta Y_{\ell m},f_{{\rm fric},\theta}\rangle
    -{\rm i}\left\langle D_\phi Y_{\ell m},\frac{{\rm i}}{s}f_{{\rm fric},\phi}\right\rangle
    &={\rm i}\gamma
    \left(
        \langle \omega r_\theta\rangle_{TY}^{\ell n}
        -\langle r^2s\partial_r\Omega\rangle_{PY}^{\ell n}
    \right)a_n
    \\&\notag\hspace{-8em}
    +{\rm i}\gamma\left(
        \left\langle \frac{\omega r}{r_\zeta}\right\rangle_L^{\ell n}
        +\left\langle \frac{\omega r_\theta^2}{rr_\zeta}\right\rangle_{TT}^{\ell n}
        -\left\langle \frac{rs}{r_\zeta}\partial_\theta\Omega\right\rangle_{PT}^{\ell n}
    \right)b_n
    +{\rm i}\gamma\left(
        \left\langle\frac{\omega r}{r_\zeta}\right\rangle_X^{\ell n}
        -\left\langle\frac{\omega r_\theta^2}{rr_\zeta}\right\rangle_{TP}^{\ell n}
        -\left\langle \frac{rs}{r_\zeta}\partial_\theta\Omega\right\rangle_{PP}^{\ell n}
    \right)c_n,
\\
    {\rm i}\langle D_\phi Y_{\ell m},f_{{\rm fric},\theta}\rangle
    -\left\langle \partial_\theta Y_{\ell m},\frac{{\rm i}}{s}f_{{\rm fric},\phi}\right\rangle
    &={\rm i}\gamma
    \left(
        \langle \omega r_\theta\rangle_{PY}^{\ell n}
        -\langle r^2s\partial_r\Omega\rangle_{TY}^{\ell n}
    \right)a_n
    \\&\notag\hspace{-8em}
    +{\rm i}\gamma\left(
        \left\langle \frac{\omega r}{r_\zeta}\right\rangle_X^{\ell n}
        +\left\langle \frac{\omega r_\theta^2}{rr_\zeta}\right\rangle_{PT}^{\ell n}
        -\left\langle \frac{rs}{r_\zeta}\partial_\theta\Omega\right\rangle_{TT}^{\ell n}
    \right)b_n
    +{\rm i}\gamma\left(
        \left\langle\frac{\omega r}{r_\zeta}\right\rangle_L^{\ell n}
        +\left\langle\frac{\omega r_\theta^2}{rr_\zeta}\right\rangle_{PP}^{\ell n}
        +\left\langle \frac{rs}{r_\zeta}\partial_\theta\Omega\right\rangle_{TP}^{\ell n}
    \right)c_n.
\end{align}

\section{Viscous damping}\label{app:visc}
The viscous force can be expressed in general curvilinear coordinates as $f_{{\rm visc},i}=\rho_0^{-1}\nabla_j{\tau^j}_i$, with
\begin{equation}
    {\tau^j}_i
    =\mu_s g^{jk}(\nabla_k\delta v_i + \nabla_i\delta v_k)
    +\left(\mu_b - \frac{2}{3}\mu_s\right)\nabla_k \delta v^k\delta^j_i,
\end{equation}
where $\nabla_i$ denotes covariant differentiation. In rigidly rotating models, $\delta{\bf v}=-{\rm i}\omega \boldsymbol{\xi}$, where $\omega$ is a constant (rotating frame) frequency. Note that because $g_{ij}=g_{ji}$ is symmetric,
\begin{align}
    \nabla_j\xi_i + \nabla_i\xi_j
    &=\partial_j\xi_i
    + \partial_i\xi_j 
    - 2\Gamma^k_{ij}\xi_k
    =g_{ik}\partial_j\xi^k
    + g_{jk}\partial_i\xi^k
    + \xi^k\partial_kg_{ij},
\end{align}
where $\Gamma^k_{ij}=(1/2)g^{kl}(\partial_ig_{jl} + \partial_j g_{li} - \partial_l g_{ij})$ are Christoffel symbols.
The viscous stress tensor can therefore be written as ${\tau^j}_i=-{\rm i}\omega(\mu_s{s^j}_i + \mu_c{d^j}_i)$, where $\mu_c=\mu_b - (2/3)\mu_s$, ${d^j}_i=\mathcal{D}\delta^j_i$, and
\begin{align}
    {s^j}_i
    &=(
       \partial_i\xi^j
       + g_{ik}g^{jl}\partial_l\xi^k
       + g^{jl}\xi^k\partial_kg_{il}
    ).
\end{align}
Because
\begin{equation}
    s^{ij}=g^{ik}\partial_k\xi^j 
    + g^{jk}\partial_k\xi^i
    + g^{jm}g^{il}\xi^k\partial_k g_{ml}
    =s^{ji}
\end{equation}
is symmetric, the covariant derivative of ${s^j}_i$ simplifies to
\begin{align}
    \nabla_j{s^j}_i
    &=\partial_j{s^j}_i + \Gamma^j_{kj}{s^k}_i - \Gamma^k_{ij}{s^j}_k
    =\frac{1}{J}\partial_j(J{s^j}_i) - \frac{1}{2}s^{jk}\partial_i g_{jk}.
\end{align}
Meanwhile,
$\nabla_j{d^j}_i
=\partial_i\mathcal{D}
$. Writing $\tilde{f}_i=\rho_0^{-1}\nabla_j(\mu_s {s^j}_i + \mu_c{d^j}_i)=({\rm i}/\omega)f_{{\rm visc},i}$ and projecting the viscous force as described in Section \ref{app:proj} introduces the (purely imaginary) terms
\begin{align}
    \langle Y_{\ell m},f_{{\rm visc},\zeta}\rangle
    &=-{\rm i}\omega\langle Y_{\ell m},\tilde{f}_\zeta\rangle,
\\
    \langle \partial_\theta Y_{\ell m},f_{{\rm visc},\theta}\rangle
    -{\rm i}\left\langle D_\phi Y_{\ell m},\frac{{\rm i}}{s}f_{{\rm visc},\phi}\right\rangle
    &=-{\rm i}\omega\left(
        \langle \partial_\theta Y_{\ell m},\tilde{f}_\theta\rangle
        +\left\langle D_\phi Y_{\ell m},\frac{1}{s}\tilde{f}_\phi\right\rangle
    \right),
\\
    {\rm i}\langle D_\phi Y_{\ell m},f_{{\rm visc},\theta}\rangle
    -\left\langle \partial_\theta Y_{\ell m},\frac{{\rm i}}{s}f_{{\rm visc},\phi}\right\rangle
    &=\omega\left(
        \langle D_\phi Y_{\ell m},\tilde{f}_\theta\rangle
        -\left\langle \partial_\theta Y_{\ell m},\frac{1}{s}\tilde{f}_\phi\right\rangle
    \right),
\end{align}
to the lefthand sides of Equations \eqref{eq:pr1}, \eqref{eq:pr2}, and \eqref{eq:pr3} (respectively). Additionally writing $\nu_s=\mu_s/\rho_0,\nu_c=\mu_c/\rho_0,$ the terms resulting from ${d^j}_i$ reduce to
\begin{align}
    -{\rm i}\left\langle
        Y_{\ell m},\frac{1}{\rho_0}\nabla_j(\omega\mu_c{d^j}_\zeta)
    \right\rangle
    &=-{\rm i}\left[
        \partial_\zeta(\left\langle\omega\nu_c\right\rangle_{YY}^{\ell n}\mathcal{D}_n)
        +\left\langle\omega\nu_c\partial_\zeta\ln\rho_0\right\rangle_{YY}^{\ell n}\mathcal{D}_n
    \right],
\\
    -{\rm i}\left[
        \left\langle \partial_\theta Y_{\ell m},\frac{1}{\rho_0}\nabla_j(\omega\mu_c{d^j}_\theta)\right\rangle
        +\left\langle D_\phi Y_{\ell m},\frac{1}{s\rho_0}\nabla_j(\omega\mu_c{d^j}_\phi)\right\rangle
    \right]
    &=-{\rm i}\left[
        \left\langle \ell(\ell+1)\omega\nu_c\right\rangle_{YY}^{\ell n}
        +\left\langle\omega\nu_c\partial_\theta\ln\rho_0\right\rangle_{TY}^{\ell n}
    \right]\mathcal{D}_n,
\\
    \left[
        \left\langle D_\phi Y_{\ell m},\frac{1}{\rho_0}\nabla_j(\omega\mu_c{d^j}_\theta)\right\rangle
        -\left\langle \partial_\theta Y_{\ell m},\frac{1}{s\rho_0}\nabla_j(\mu_c{d^j}_\phi)\right\rangle
    \right]
    &=-{\rm i}\left\langle \omega\nu_c\partial_\theta\ln\rho_0\right\rangle_{PY}^{\ell n}\mathcal{D}_n.
\end{align}
These expressions include the effects of differential rotation, which \texttt{SPORT} currently supports only for purely bulk viscosities. 

For the rest of the viscous terms, \texttt{SPORT} builds and projects operators that automatically map spectral coefficients to $\nabla_j(\mu_s{s^j}_i)$ directly, rather than writing out individual equations for $a_\ell$, $b_\ell$, $c_\ell$ \citep[as was done in][]{Dewberry2023}. In addition to the metric tensor and its inverse, these operators require the use of the partial derivatives
\begin{align}
    \partial_\zeta g_{ij}
    =\left[
        \begin{matrix}
            2r_\zeta r_{\zeta\zeta} & 
            r_{\zeta\zeta} r_{\theta} + r_\zeta r_{\zeta\theta} 
            & 0 \\
            r_{\zeta\zeta} r_{\theta} + r_\zeta r_{\zeta\theta} & 
            2rr_\zeta+2r_\theta r_{\zeta\theta} & 
            0 \\
            0 & 0 & 2rr_\zeta s^2
        \end{matrix}
    \right],
\hspace{1em}
    \partial_\theta g_{ij}
    =\left[
        \begin{matrix}
            2r_\zeta r_{\zeta\theta} & 
            r_{\zeta\theta} r_{\theta} + r_\zeta r_{\theta\theta} & 
            0 \\
            r_{\zeta\theta} r_{\theta} + r_\zeta r_{\theta\theta} & 
            2rr_\theta+2r_{\theta}r_{\theta\theta} & 
            0 \\
            0 & 0 & 2rs(r_\theta s + rc)
        \end{matrix}
    \right],
\end{align}
and $\partial_\phi g_{ij}=0,\forall i,j.$ Additionally, we make use of the fact that integration by parts gives
\begin{align}
    \left\langle 
        \psi,\frac{1}{\rho_0J}\partial_j(J\rho_0\nu_s{s^j}_i)
    \right\rangle
    &=\left\langle
        \psi,
        \nu_s \left[
            \partial_\zeta{s^\zeta}_i
            +\partial_\phi{s^\phi}_i
            +{s^\zeta}_i\partial_\zeta\ln (J\mu_s)
            +{s^\theta}_i\partial_\theta\ln(J\rho_0)
            -\frac{c}{s}{s^\theta}_i
        \right]
    \right\rangle
    -\langle
        \partial_\theta\psi,
        \nu_s{s^\theta}_i
    \rangle,
\end{align}
for an arbitrary function $\psi(\theta)$. The projections of the shear viscous force terms can therefore be written as
\begin{align}
    \left\langle 
        Y_{\ell m},
        \frac{1}{\rho_0}\nabla_j(\mu_s {s^j}_\zeta)
    \right\rangle
    &=\left\langle
        Y_{\ell m},
        \nu_s \left[
            \partial_\zeta{s^\zeta}_\zeta
            +\partial_\phi{s^\phi}_\zeta
            +\partial_\zeta\ln (J\mu_s){s^\zeta}_\zeta
            +\partial_\theta\ln(J\rho_0){s^\theta}_\zeta
            -\frac{1}{2}s^{jk}\partial_\zeta g_{jk}
            -\frac{c}{s}{s^\theta}_\zeta
        \right]
    \right\rangle
    \\&\hspace{1em}\notag
    -\langle
        \partial_\theta Y_{\ell m},
        \nu_s{s^\theta}_\zeta
    \rangle
\\
    \left\langle
        \partial_\theta Y_{\ell m},\ 
        \frac{1}{\rho_0}\nabla_j(\mu_s {s^j}_\theta)
    \right\rangle
    &=\left\langle
        \partial_\theta Y_{\ell m},
        \nu_s \left[
            \partial_\zeta{s^\zeta}_\theta
            +\partial_\phi{s^\phi}_\theta
            +\partial_\zeta\ln (J\mu_s){s^\zeta}_\theta
            +\partial_\theta\ln(J\rho_0){s^\theta}_\theta
            -\frac{1}{2}s^{jk}\partial_\theta g_{jk}
        \right]
    \right\rangle
    \\&\hspace{1em}\notag
    +\left\langle
        \left[\ell(\ell+1)-\frac{m^2}{s^2}\right]Y_{\ell m},
        \nu_s{s^\theta}_\theta
    \right\rangle
\\
    \left\langle
        D_\phi Y_{\ell m},
        \frac{1}{s\rho_0}\nabla_j(\mu_s{s^j}_\phi)
    \right\rangle
    &=\left\langle
        D_\phi Y_{\ell m},
        \frac{\nu_s}{s}\left[
            \partial_\zeta{s^\zeta}_\phi
            +\partial_\phi{s^\phi}_\phi
            +\partial_\zeta\ln (J\mu_s){s^\zeta}_\phi
            +\partial_\theta\ln(J\rho_0){s^\theta}_\phi
            +\frac{c}{s}{s^\theta}_\phi
        \right]
    \right\rangle
    \\&\hspace{1em}\notag
    +\left\langle
        \partial_\theta Y_{\ell m},
        \frac{\nu_s}{s}D_\phi{s^\theta}_\phi
    \right\rangle,
\\
    \left\langle
        D_\phi Y_{\ell m},
        \frac{1}{\rho_0}\nabla_j(\mu_s{s^j}_\theta)
    \right\rangle
   &=\left\langle
        D_\phi Y_{\ell m},
        \nu_s \left[
            \partial_\zeta{s^\zeta}_\theta
            +\partial_\phi{s^\phi}_\theta
            +\partial_\zeta\ln (J\mu_s){s^\zeta}_\theta
            +\partial_\theta\ln(J\rho_0){s^\theta}_\theta
            -\frac{1}{2}s^{jk}\partial_\theta g_{jk}
        \right]
    \right\rangle
    \\&\hspace{1em}\notag
    +\langle
        \partial_\theta Y_{\ell m},
        \nu_sD_\phi {s^\theta}_\theta
    \rangle,
\\
    \left\langle
        \partial_\theta Y_{\ell m}, 
        \frac{1}{s\rho_0}\nabla_j(\mu_s{s^j}_\phi)
    \right\rangle
    &=\left\langle
        \partial_\theta Y_{\ell m},
        \frac{\nu_s}{s} \left[
            \partial_\zeta{s^\zeta}_\phi
            +\partial_\phi{s^\phi}_\phi
            +\partial_\zeta\ln (J\mu_s){s^\zeta}_\phi
            +\partial_\theta\ln(J\rho_0){s^\theta}_\phi
            +\frac{c}{s}{s^\theta}_\phi
        \right]
    \right\rangle
    \\&\hspace{1em}\notag
    +\left\langle
        \left[\ell(\ell+1)- \frac{m^2}{s^2}\right]Y_{\ell m},
        \frac{\nu_s}{s}{s^\theta}_\phi
    \right\rangle.
\end{align}

\subsection{Boundary conditions}
The inclusion of shear viscosity raises the order of the linearized equations, necessitating modification of the boundary and interface conditions. For viscous calculations, \texttt{SPORT} replaces the continuity (disappearance) of the Lagrangian pressure variation $\Delta P=-\Gamma_1P_0\mathcal{D}$ at interfaces (the rotating body's surface) with that of $\mathcal{T}^{\zeta\zeta},$ where
\begin{equation}
    \mathcal{T}^{ij}
    =-\Delta Pg^{ij} + \tau^{ij}
    =\Gamma_1P_0\mathcal{D}g^{ij} -{\rm i}\omega(\mu_s s^{ij} + \mu_c\mathcal{D}g^{ij})
\end{equation}
is the total stress tensor (at the perturbed interface). \texttt{SPORT} additionally imposes the continuity of the tangential components $\mathcal{T}^{\theta\zeta}$ and $\mathcal{T}^{\phi\zeta}$. An additional $4N_\ell (N_s+1)$ local solutions are added to the corpus presented in Equations \eqref{eq:lsol0}-\eqref{eq:lsol4}, for which Dirichlet boundary conditions are imposed on the spheroidal and toroidal coefficients $b_\ell$ and $c_\ell$ at the inner and outer boundaries of each subdomain. The requirement that $\mathcal{T}^{\theta\zeta}$ and $\mathcal{T}^{\phi\zeta}$ be continuous then provides the contraints needed to determine the amplitudes for these additional solutions. Specifically, omitting the indices $q,k,j$ used to identify local solutions in Section \ref{sec:lwave}, the projections $D^{qkj}_{i\ell}$ appearing in Equation \eqref{eq:Deqn} are replaced by

\begin{equation}
    N_{i\ell}=\langle Y_{\ell m},\mathcal{T}^{\zeta\zeta}|_{\zeta_i}\rangle,
\end{equation}
while the projections
\begin{align}
    I_{i\ell}
    &=\langle
        \partial_\theta Y_{\ell m},
        \mathcal{T}^{\theta\zeta}|_{\zeta_i}
    \rangle
    -{\rm i}\langle
        D_\phi Y_{\ell m},
        {\rm i}s\mathcal{T}^{\phi\zeta}|_{\zeta_i}
    \rangle,
\\
    T_{i\ell}
    &={\rm i}\langle D_\phi Y_{\ell m},\mathcal{T}^{\theta\zeta}|_{\zeta_i}\rangle
    -\langle \partial_\theta Y_{\ell m},{\rm i}s\mathcal{T}^{\phi\zeta}|_{\zeta_i}\rangle
\end{align}
are used in analogous matching conditions to those of Equations \eqref{eq:Deqn}-\eqref{eq:Peqn} to determine the amplitudes of the additional solutions to the homogeneous problem.

\subsection{Spherical limit}\label{app:sphv}
The viscous dissipation implementation simplifies considerably in the absence of centrifugal flattening. This sub-appendix describes the collapse of the projected force terms as a point of comparison with previous work \citep[in particular][]{Ogilvie2004}, and of numerical validation. \texttt{SPORT} itself includes a spherical implementation of viscous dissipation both as a numerical check, and a more performant option for models in which centrifugal forces are ignored.

In the limit of spherical coordinates, the stress tensor components reduce to
\begin{align}
    s^{\zeta\zeta}
    ={s^\zeta}_\zeta
    &=2\partial_\zeta \xi^\zeta,
\\
    s^{\theta\zeta}=s^{\zeta\theta}
    ={s^\theta}_\zeta=\frac{1}{r^2}{s^\zeta}_\theta
    &=\frac{1}{r^2}\partial_\theta \xi^\zeta 
    +\partial_\zeta \xi^\theta,
\\
    s^{\phi\zeta}=s^{\zeta\phi}
    ={s^\phi}_\zeta
    =\frac{1}{r^2s^2}{s^\zeta}_\phi
    &=\frac{1}{r^2s^2}\partial_\phi \xi^\zeta 
    +\partial_\zeta\xi^\phi,
\\
    s^{\theta\theta}
    =\frac{1}{r^2}{s^\theta}_\theta
    &=\frac{2}{r^2}\left(
        \partial_\theta\xi^\theta
        +\frac{1}{r}\xi^\zeta
    \right),
\\
    s^{\theta\phi}=s^{\phi\theta}
    =\frac{1}{r^2s^2}{s^\theta}_\phi
    =\frac{1}{r^2}{s^\phi}_\theta
    &=\frac{1}{r^2}\left(
        \partial_\theta\xi^\phi
        +\frac{1}{s^2}\partial_\phi\xi^\theta
    \right),
\\
    s^{\phi\phi}
    &=\frac{2}{r^2s^2}\left(
        \partial_\phi \xi^\phi
        +\frac{1}{r}\xi^\zeta
        +\frac{c}{s}\xi^\theta
    \right).
\end{align}
Noting that in the spherical limit
$\Gamma^\zeta_{\theta\theta}=-r,
\Gamma^\zeta_{\phi\phi}=-rs^2,
\Gamma^\theta_{\theta\zeta}=1/r,
\Gamma^\theta_{\phi\phi}=-sc,
\Gamma^\phi_{\phi\zeta}=1/r,
\Gamma^\phi_{\phi\theta}=c/s,$
with all other Christoffel symbols vanishing, the covariant derivative
$\nabla_j{s^j}_i
=\partial_j{s^j}_i + \Gamma^j_{kj}{s^k}_i - \Gamma^k_{ij}{s^j}_k$ 
has the components
\begin{align}
    \nabla_j{s^j}_\zeta
    &=\Delta_s\xi^\zeta
    -\frac{2}{r^2}\xi^\zeta
    -\frac{2}{rs}\partial_\theta(s\xi^\theta)
    -\frac{2}{r}\partial_\phi \xi^\phi
    +\partial_\zeta\mathcal{D},
\\
    \nabla_j{s^j}_\theta
    &=r\Delta_s(r\xi^\theta)
    -\frac{1}{s^2}\xi^\theta
    +\frac{2}{r}\partial_\theta\xi^\zeta 
    -\frac{2c}{s}\partial_\phi\xi^\phi
    +\partial_\theta\mathcal{D},
\\
    \nabla_j{s^j}_\phi
    &=rs\Delta_s(rs\xi^\phi)
    -\xi^\phi
    +\frac{2}{r}\partial_\phi\xi^\zeta
    +\frac{2c}{s}\partial_\phi\xi^\theta
    +\partial_\phi\mathcal{D},
\end{align}
where $\Delta_s$ is the scalar Laplacian in spherical coordinates:
\begin{equation}
    \Delta_sh
    =\frac{1}{r^2}\left[
        \partial_r(r^2\partial_rh)
        +\frac{1}{s}\partial_\theta(s\partial_\theta h)
        +\frac{1}{s^2}\partial^2_{\phi\phi}h
    \right]
\end{equation}
for scalar functions $h(r,\theta,\phi).$ Then the components of
\begin{align}
    \tilde{f}_i
    &=\nu_s(
        \nabla_j{s^j}_i
        +{s^j}_i\partial_j\ln\mu_s
    )
    +\nu_c(
        \partial_i\mathcal{D}
        +\mathcal{D}\partial_i\ln\mu_c
    )
\end{align}
expand as
\begin{align}
    \tilde{f}_\zeta
    &=\nu_s\left[ 
        \Delta_s\xi^\zeta 
        -\frac{2}{r^2}\xi^\zeta
        -\frac{2}{r}\left(
            \frac{1}{s}\partial_\theta(s\xi^\theta)
            +\partial_\phi \xi^\phi
        \right)
    \right]
    +2\nu_s\partial_\zeta\xi^\zeta\partial_\zeta\ln\mu_s
    +(\nu_s +\nu_c)\partial_\zeta\mathcal{D}
    +\nu_c\mathcal{D}\partial_\zeta\ln\mu_c,
\\
    \tilde{f}_\theta
    &=\nu_s\left[
        r\Delta_s(r\xi^\theta)
        -\frac{1}{s^2}\xi^\theta
        +\frac{2}{r}\partial_\theta\xi^\zeta 
        -\frac{2c}{s}\partial_\phi\xi^\phi
    \right]
    +\nu_s(
        \partial_\theta\xi^\zeta 
        + r^2\partial_\zeta\xi^\theta
    )\partial_\zeta\ln\mu_s
    +(\nu_s + \nu_c)\partial_\theta\mathcal{D},
\\
    \tilde{f}_\phi
    &=\nu_s\left[
        rs\Delta_s(rs\xi^\phi)
        -\xi^\phi
        +\frac{2}{r}\partial_\phi\xi^\zeta
        +\frac{2c}{s}\partial_\phi\xi^\theta
    \right]
    +\nu_s(
        \partial_\phi \xi^\zeta 
        +r^2s^2\partial_\zeta\xi^\phi
    )\partial_\zeta\ln\mu_s
    +(\nu_s+\nu_c)\partial_\phi\mathcal{D}.
\end{align}
Projecting the $\zeta=r$ component $\tilde{f}_\zeta$ therefore produces
\begin{align}
    \langle
        Y_{\ell m},
        \tilde{f}_\zeta
    \rangle
    &=\nu_s\left\{
        \partial^2_{rr}
        +2\partial_r\ln(r\mu_s)\partial_r
        -\frac{1}{r^2}[\ell(\ell+1)+2]
    \right\}a_\ell
    +\frac{2\nu_s}{r^2}\ell(\ell+1)b_\ell
    +[
        (\nu_s +\nu_c)\partial_r 
        +\nu_c\partial_r\ln\mu_c
    ]D_\ell,
\end{align}
while for arbitrary angular functions $\psi_\ell(\theta,\phi),$ 
\begin{align}
    \langle 
        \psi_\ell,
        \tilde{f}_\theta
    \rangle
    &=\langle
        \psi_\ell,
        \partial_\theta Y_{nm}
    \rangle
    [
        \nu_s\partial_r\ln(r^2\mu_s)a_n
        +(\nu_s + \nu_c)D_n
    ]
    +\nu_s r\langle
        \psi_\ell,
        \partial_\theta[\Delta_s(b_nY_{nm})]
    \rangle
    \\&\notag
    -{\rm i}\nu_s r\langle 
        \psi_\ell,
        D_\phi[\Delta_s(c_nY_{nm})]
    \rangle
    +\nu_s r^2\partial_r\ln\mu_s
    \left[
        \langle
            \psi_\ell,
            \partial_\theta Y_{nm}
        \rangle
        \partial_r\left(\frac{b_n}{r}\right)
        -{\rm i}
        \langle
            \psi_\ell,
            D_\phi Y_{nm}
        \rangle \partial_r\left(\frac{c_n}{r}\right)
    \right].
\end{align}
Here we have used the identities
\begin{align}
    \Delta_s(g\partial_\theta Y_{nm})
    &=\partial_\theta\Delta_s(gY_{nm})
    +\frac{g}{r^2}\left(
        \partial_\theta Y_{nm}/s^2
        +\frac{2c}{s}D_\phi D_\phi Y_{nm}
    \right),
\\
    \Delta_s(gD_\phi Y_{nm})
    &=D_\phi\Delta_s(g Y_{nm})
    +\left( 
        \frac{1}{s^2}D_\phi Y_{nm}
        - \frac{2gc}{r^2s}D_\phi\partial_\theta Y_{nm}
    \right),
\end{align}
for arbitrary radial functions $g(r),$ which in turn follow from
\begin{align}
    \partial_\theta\left[
        \frac{1}{s}\partial_\theta(s\partial_\theta \psi_\ell)
    \right]
    &=\frac{1}{s}
    \partial_\theta(s\partial^2_{\theta\theta}\psi_\ell)
    -\frac{1}{s^2}\partial_\theta\psi_\ell,
\\
    \partial_\theta\left(
        \frac{1}{s^2}\partial^2_{\phi\phi}\psi_\ell
    \right) 
    &=\frac{1}{s^2}\left(
        \partial^3_{\phi\phi\theta}\psi_\ell
        - \frac{2c}{s}\partial^2_{\phi\phi}\psi_\ell
    \right).
\end{align}
Similarly,
\begin{align}
    \left\langle\psi_\ell,
        \frac{1}{s}\tilde{f}_\phi
    \right\rangle
    &=\langle\psi_\ell,
        D_\phi Y_{nm}
    \rangle
    [
        \nu_s\partial_r\ln(r^2\mu_s)a_n
        +(\nu_s+\nu_c)D_n
    ]
    +\nu_s r
    \langle\psi_\ell,
        D_\phi[\Delta_s( b_nY_{nm})]
    \rangle
    \\\notag&
    +{\rm i}\nu_s r
    \langle\psi_\ell,
        \partial_\theta[\Delta_s(c_nY_{nm})]
    \rangle
    +\nu_s r^2\partial_r\ln\mu_s
    \left[
        \langle\psi_\ell,
            D_\phi Y_{nm}
        \rangle
        \partial_r\left(\frac{b_n}{r}\right)
        +{\rm i}
        \langle\psi_\ell,
            \partial_\theta Y_{nm}
        \rangle
        \partial_r\left(\frac{c_n}{r}\right)
    \right].
\end{align}
From Equations \eqref{eq:hid} and \eqref{eq:tid}, the spheroidal part of the viscous force then projects onto
\begin{align}
    \langle
        \partial_\theta Y_{\ell m},
        \tilde{f}_\theta
    \rangle
    &+\left\langle
        D_\phi Y_{\ell m},
        \frac{1}{s}\tilde{f}_\phi
    \right\rangle
\\\notag&
    =\ell(\ell+1)\nu_s \left\{
        \partial_r\ln(r^2\mu_s)a_\ell
        +\frac{1}{r}\left[
            \partial_r(r^2\partial_r b_\ell) 
            -\ell(\ell+1)b_\ell
        \right]
        +r^2\partial_r\ln\mu_s\partial_r\left(\frac{b_n}{r}\right)
        +(1 + \nu_c/\nu_s)D_\ell
    \right\}
\end{align}
and the toroidal part projects onto
\begin{align}
    \langle D_\phi Y_{\ell m},\tilde{f}_\theta\rangle
    &-\left\langle 
        \partial_\theta Y_{\ell m},
        \frac{1}{s}\tilde{f}_\phi
    \right\rangle
    =-{\rm i}\nu_s\ell(\ell+1)\left\{
        \frac{1}{r}\left[ 
            \partial_r(r^2\partial_r c_\ell)
            -\ell(\ell+1)c_\ell
        \right]
        +r^2\partial_r\ln\mu_s\partial_r
        \left(\frac{c_\ell}{r}\right)
    \right\}.
\end{align}
These projections agree with the viscous terms appearing in Equations $153-156$ of \cite{Ogilvie2004}.

Meanwhile, the projections of the normal and tangential stress perturbation $\mathcal{T}^{j\zeta}$ used in interface conditions reduce to
\begin{align}
    \langle Y_{\ell m},\mathcal{T}^{\zeta\zeta}\rangle
    &=(\Gamma_1P_0-{\rm i}\omega\mu_c)\mathcal{D}_\ell
    -2{\rm i}\omega\mu_s\partial_ra_\ell,
\\
    \langle
        \partial_\theta Y_{\ell m},
        \mathcal{T}^{\theta\zeta}
    \rangle
    -{\rm i}\langle
        D_\phi Y_{\ell m},
        {\rm i}s\mathcal{T}^{\phi\zeta}
    \rangle
    &=-{\rm i}\omega\mu_s\ell(\ell+1)\left[
        \frac{a_\ell}{r^2}+
        \partial_r\left(\frac{b_n}{r}\right)
    \right],
\\
    {\rm i}\langle D_\phi Y_{\ell m},\mathcal{T}^{\theta\zeta}\rangle
    -\langle \partial_\theta Y_{\ell m},{\rm i}s\mathcal{T}^{\phi\zeta}\rangle
    &=-{\rm i}\omega\mu_s\ell(\ell+1)
    \partial_r\left(\frac{c_\ell}{r}\right).
\end{align}
We have verified numerically that these projections, of both the viscous force and total stress components, agree with the output of the analogous spheroidal projections in the spherical limit. 


\bibliography{sport}{}
\bibliographystyle{aasjournalv7.1}



\end{document}